\documentclass{IEEEtran}
\usepackage{cite}
\usepackage{amsmath,amssymb,amsfonts}
\usepackage{algorithmic}
\usepackage{graphicx}
\usepackage{textcomp}
\def\BibTeX{{\rm B\kern-.05em{\sc i\kern-.025em b}\kern-.08em    T\kern-.1667em\lower.7ex\hbox{E}\kern-.125emX}}

\usepackage{amsmath,amsthm,amssymb}
\usepackage{enumitem}
\usepackage[dvipsnames]{xcolor}
\usepackage{hyperref}
\hypersetup{colorlinks=true, linkcolor=blue, filecolor=blue, urlcolor=blue,citecolor=blue}
\usepackage{graphicx}
\usepackage{caption}
\usepackage{subcaption}
\usepackage{placeins}
\usepackage{tikz}
\usepackage[dvipsnames]{xcolor}
\usetikzlibrary{arrows,shapes,calc,intersections,through,backgrounds,positioning,patterns,arrows.meta}
\newcommand{\arc}[1]{%
	\tikz[baseline=(X.base)]{
		\node[inner sep=0pt] (X) {$#1$};
		\draw ([yshift=1pt]X.north west) to[bend left=15] ([yshift=1pt]X.north east);
	}%
}

\usepackage[linesnumbered,ruled,vlined]{algorithm2e}

\theoremstyle{theorem}
\newtheorem{theorem}{Theorem}
\newtheorem{corollary}{Corollary}
\newtheorem{lemma}{Lemma}

\theoremstyle{definition}
\newtheorem{definition}{Definition}

\newtheorem*{problem*}{Problem}
\newtheorem*{solution*}{Solution Approach}
\newtheorem{assumption}{Assumption}
\theoremstyle{remark}
\newtheorem{remark}{Remark}
\newtheorem{example}{Example}

\def\x{\mathbf{x}}

\def\mR{\mathcal R}
\def\R{{\mathbb R}}

\def\S{\mathbb S}
\def\r{\Delta t}
\def\X{\mathbf X}
\newcommand{\thetas}[1]{\theta_{#1}^\star}
\newcommand{\psis}[1]{\psi_{#1}^\star}
\newcommand{\AG}[1]{\textcolor{blue}{#1}}

\newcommand{\chg}[1]{\textcolor{Maroon}{#1}} 

\DeclareMathOperator*{\argmax}{arg\,max}
\DeclareMathOperator*{\argmin}{arg\,min}
\DeclareMathOperator{\col}{col}
\usepackage{comment}

\begin{document}
	\title{Real-Time Pareto Strategy Synthesis for Single-Pursuer Multi-Evader Target Guarding Under Asymmetric Information}
	\author{
		Abinash Agasti, Jitesh Mohanan, Nikhil Sobanbabu, Puduru Viswanadha Reddy, Bharath Bhikkaji
		\thanks{A. Agasti, P. V. Reddy and B. Bhikkaji are with the Department of Electrical Engineering, Indian Institute of Technology-Madras, Chennai, 600036, India. J. Mohanan is with Micron Technology, Inc. N. Sobanbabu is with the Department of Electrical and Computer Engineering, Carnegie Mellon University.
			(e-mail: abinashagasti@outlook.com, jiteshnov1@gmail.com,
			nikhilsobanbabu@gmail.com, vishwa@ee.iitm.ac.in, bharath@ee.iitm.ac.in)}}
	
	\maketitle 
\begin{abstract}
	This article considers a one-pursuer, $n$-evader target-guarding game in which an informed pursuer seeks to capture multiple decentralized evaders before any of them invades a stationary target. Inspired by intrusion scenarios where evaders lack communication while the pursuer observes the full configuration, we formulate an asymmetric-information game in which each evader executes the Nash strategy of its perceived one-versus-one subgame. The pursuer must counter multiple simultaneous threats without prescribing an a priori capture order. Using a state-dependent threat function for each evader, we formulate the pursuer’s heading selection as a multi-objective optimization problem and analytically  characterize its Pareto-optimal solution set. Motivated by practical  implementation, we adapt this framework to a sampled-data setting and propose a real-time pursuer strategy that is Pareto-optimal and guarantees target safety and finite-time capture of all evaders, provided the target initially lies within the pursuer’s dominance region and the capture radius exceeds twice the per-step travel distance. We further develop an augmented strategy that guarantees target safety against arbitrary evader headings, at the cost of a larger capture radius. Finally, numerical simulations and robotic testbed experiments validate the theoretical results.
\end{abstract}

\section{Introduction}
\label{sec:introduction}
Securing high-value assets against unauthorized intrusion is a critical challenge across defense and civilian domains, including the protection of military bases, naval vessels, borders, airports, and power plants \cite{nahin_2012,brown_2006,weintraub_2020,shishika_2020}. These scenarios are naturally modeled as target-guarding and reach-avoid games, in which a team of \emph{evaders} attempts to invade a protected target while a team of \emph{pursuers} seeks to capture all evaders before any breach occurs.

In this paper, we consider a single-pursuer, multi-evader target-guarding game motivated by scenarios such as multiple rogue drones approaching an airfield, intruders converging on a restricted facility from multiple directions, or fast boats targeting an offshore platform. In many practical settings, inter-evader communication is unreliable, costly, or deliberately avoided to prevent detection \cite{hayat_2016,chamola_2021}. As a result, multiple evaders do not necessarily execute a coordinated team strategy. Even if an evader is aware of other attackers, it cannot reliably condition its actions on their states or intentions \cite{scott_2018,pou_2023}. Furthermore, evaders often lack complete knowledge of the pursuer's capabilities or global defense plan. Consequently, the pursuer faces a group of independently acting evaders and must continually re-prioritize threats as the engagement evolves. This setting raises two fundamental questions:
\begin{enumerate}[label=\alph*)]
	\item How can the pursuer synthesize a real-time, implementable strategy against decentralized evaders?
	\item Under what conditions does this strategy guarantee target safety and finite-time capture of all evaders?
\end{enumerate}

\subsection{Contributions}

This paper synthesizes a pursuer strategy for a target-guarding game involving decentralized evaders and a globally informed pursuer. Under this asymmetric information structure, each evader models the engagement as an independent one-versus-one game against the pursuer and executes its corresponding local Nash strategy. {The pursuer, however, must counter all of these locally rational evaders simultaneously. Since each evader pursues its own one-versus-one objective, no single heading is, in general, optimal against all of them, and pre-assigning a fixed capture sequence may compromise responsiveness to the evolving game geometry. Synthesizing an effective pursuer strategy is therefore non-trivial.} To address this challenge, the main contributions of this article are as follows:

\begin{enumerate}
	\item \textbf{Asymmetric-Information Game Formulation:} We formulate a single-pursuer, multi-evader target-guarding game in which each evader plays the Nash strategy of its perceived one-versus-one subgame, while the pursuer leverages global state information. Within this framework, we seek {a real-time implementable feedback} pursuer strategy that avoids prescribing an a priori capture order.
	
	\item \textbf{State-Dependent Threat:} We introduce a quantitative threat function (Definition~\ref{def:notations}) to evaluate the instantaneous invasion risk posed by each evader. In Theorem~\ref{theorem:concave}, we derive an explicit analytical expression for this function and establish its key properties, translating the pursuer's multi-threat balancing problem into a structured decision framework.
	
	\item \textbf{Multi-Objective Optimization Formulation:} We cast the pursuer's instantaneous decision-making as a multi-objective optimization problem (MOOP) using the individual threat functions as objectives. We analytically characterize its Pareto-optimal solution set in Theorem~\ref{theorem:ne}. {Since the relative urgency of the evaders changes as the game evolves, characterizing the entire Pareto-optimal set allows the pursuer to select its heading online rather than fixing a weighting of the threats in advance.}
	
	\item \textbf{Sampled-Data Pursuer Strategy and Guarantees:} {Since physical robots sense and update their controls only at discrete instants, we propose a sampled-data pursuer strategy that selects a single heading from the Pareto-optimal set. At each sampling instant, the pursuer adopts the one-versus-one Nash heading against the evader that will be closest to the target at the next sampling instant. The resulting strategy requires no predetermined capture sequence and guarantees both target safety and finite-time capture of all evaders under mild initial-dominance and capture-radius conditions (Theorems~\ref{thm:safety} and~\ref{thm:ftcapture}). We validate its real-time feasibility through numerical simulations and hardware experiments.}
	
	\item \textbf{Robustness to Arbitrary Evader Strategies:} Relaxing the assumption that evaders adhere to their perceived one-versus-one Nash strategies, we augment our strategy with a reactive term. In Theorem~\ref{theorem:finite_safety}, we prove that this augmented strategy guarantees target safety against arbitrary evader headings, trading off a stricter capture-radius requirement for worst-case robustness.
\end{enumerate}

\subsection{Novelty and Comparison with the Existing Literature}

{This work studies target guarding by a single informed pursuer against multiple decentralized evaders under asymmetric information, a setting that lies at the intersection of three research streams:} (i) target-guarding and reach-avoid games, (ii) asymmetric-information differential games, and (iii) multi-objective Pareto strategy synthesis.

The first stream addresses target-guarding and multiplayer reach-avoid games under symmetric information. The canonical one-pursuer one-evader target-guarding game was introduced by Isaacs \cite{isaacs_1965} and further analyzed in \cite{pachter_2019,jitesh_2019,lee_2022}. These studies geometrically characterize the equilibrium strategies. Subsequent extensions to multiplayer target-guarding and reach-avoid games typically consider multi-pursuer teams, decomposing the global interaction into tractable subgames via assignment, matching, or barrier-based synthesis \cite{tomlin_2017,garcia_multiple_2020,garcia_2020,chen_2022,yan_2019}.

Closer to our setup are single-pursuer, multi-evader formulations studied in both standard pursuit--evasion \cite{breakwell_1979,fuchs_2010,tomlin_2013} and target-guarding contexts \cite{garcia_2019,deng_2024,lee_2024}. These works typically reduce the multi-evader interaction to a sequence of one-versus-one subgames. For the one-pursuer two-evader setting, \cite{garcia_2019,deng_2024} evaluate both possible capture orders and select the optimal one, whereas \cite{lee_2024} considers $n$ evaders but fixes the capture sequence a priori. Since the number of candidate capture orders grows factorially with $n$, evaluating them to identify one that guarantees the capture of all evaders quickly becomes computationally prohibitive. Consequently, the single-pursuer multi-evader target-guarding problem for an arbitrary number of evaders without a prescribed capture order remains largely unexplored. Moreover, all of these works rely on common-knowledge assumptions, overlooking settings in which the pursuer exploits the decentralized nature of evaders that reason solely through local one-versus-one encounters.

The second stream examines differential games with asymmetric or partial information. Foundational works establish unequal information and the absence of common knowledge as rigorous structural features of differential games \cite{cardaliaguet_2007,oliu_2014,cardaliaguet_2012,chen_1972,larsson_2018}. Recent pursuit--evasion studies apply these concepts to target defense, modeling asymmetry through sensing-induced phases in one-versus-one games \cite{shishika_2021}, Bayesian estimation under limited observations in multiplayer settings \cite{singh_2021}, or deceptive tactics driven by hidden parameters and information-limiting actions \cite{comandur_2024,wu_2025}. 
Most relevant to our setting, \cite{yan_2021} studies a one-pursuer, two-evader reach-avoid game with a non-anticipative (leader--follower) information structure, in which the pursuer has access to the evaders' control inputs and the evaders act cooperatively. In these works, the information asymmetry stems from sensing limitations, estimation, deception, or the order of decisions. In contrast, the asymmetry considered in our work stems from the evaders' decentralized reasoning{:} each evader acts according to its perceived one-versus-one subgame, and the resulting predictable behavior is exploited by a single pursuer facing multiple evaders.

A third related direction investigates differential games with vector payoffs and Pareto strategy synthesis, providing a framework for handling competing objectives without scalar aggregation \cite{ghose_1989,tian_2024}. In our work, Pareto optimality emerges directly from the pursuer's need to balance simultaneous, evader-specific invasion risks in real time under asymmetric information.

In summary, prior studies offer strong foundations {in} target-guarding games, asymmetric-information pursuit--evasion, and multi-objective Pareto strategy synthesis, yet their intersection remains largely unexplored. Existing single-pursuer, multi-evader works are restricted to two-evader settings or a priori fixed capture orders, while asymmetric-information models overlook how an informed pursuer can exploit decentralized evaders limited to local one-versus-one reasoning. {Moreover, no implementable Pareto-based pursuer strategy with safety and capture guarantees has been developed in this setting. We address these gaps by formulating a target-guarding game between a single informed pursuer and multiple decentralized evaders, each of which adopts the Nash strategy of its perceived one-versus-one subgame with the pursuer. Exploiting this information structure, we synthesize a sampled-data, Pareto-optimal pursuer strategy that prioritizes evaders online, without a prescribed capture sequence, while guaranteeing target safety and finite-time capture of all evaders.}

The remainder of the paper is organized as follows. Section~\ref{sec:prel_prob} formulates the problem and its information structure, establishes the evaders’ optimal strategies in Section~\ref{sec:evader_strategies}, discusses the challenges of the resulting multiplayer game in Section~\ref{subsec:1vn_challenges}, {states the problem in Section~\ref{subsec:problem}, and outlines the solution approach in Section~\ref{subsec:solution}}. Section~\ref{sec:pursuer_opt} addresses the pursuer's decision problem: Section~\ref{subsec:moop} introduces a threat function corresponding to each evader and establishes its properties, {and} Section~\ref{subsec:pareto} poses the pursuer decision problem as a MOOP and characterizes the set of Pareto{-}optimal pursuer strategies. {Section~\ref{sec:sampled_data} develops the sampled-data strategy: Section~\ref{subsec:sd_controller} selects a single pursuer heading from this set, Sections~\ref{subsec:safety} and~\ref{subsec:ftcapture} show that the resulting strategy guarantees target safety and finite-time capture of all evaders, respectively, and Section~\ref{subsec:robust} augments it to address evader deviations from their assumed strategies.} Experimental validations and simulation studies are presented in Section~\ref{sec:experimental}, followed by concluding remarks in Section~\ref{sec:conclusion}.

\subsection{Notation}
\label{subsec:notation} 
Let $\mathbb{R}^n$ denote the $n$-dimensional Euclidean space, and let $\lVert \mathbf{x} \rVert$ denote the Euclidean norm of any vector $\mathbf{x}\in\R^n$. Let $\mathbb S^1 := [0, 2\pi)$ denote the space of heading angles, with all angular operations on $\mathbb S^1$ understood modulo $2\pi$. The set of non-negative integers is denoted by $\mathbb N$ and that of all integers is denoted by $\mathbb Z$. {The complement of a set $\mathcal{B}$ is denoted by $\mathcal{B}^c$.} Let ${e(\theta):=(\cos\theta,\sin\theta)}$. Let $\partial_{x}f(x,y)$ denote the partial derivative of $f$ with respect to the variable $x$. The transpose of a vector $\x$ is denoted by $\x^\top$. {For a finite index set $\mathcal I$, $\col\{x_i\}_{i\in\mathcal I}$ denotes the column vector obtained by stacking $x_i$, $i\in\mathcal I$, in increasing order of $i$.} Consider a function $ad:\mathbb S^1\times\mathbb S^1\rightarrow [0,\pi]$ mapping two heading angles on the unit circle to the shortest angular distance between them, defined by
\begin{equation}
	ad(\theta_1,\theta_2)=\min\{|\theta_1-\theta_2|,2\pi-|\theta_1-\theta_2|\}. \label{eq:theta_def}
\end{equation}
	
	\section{Preliminaries and Problem Formulation}
	\label{sec:prel_prob} 
	
	{We consider a target-guarding game (TGG) in which $n$ evaders seek to invade a stationary target, while a single pursuer aims to capture all evaders before any of them invades the target. Hereafter, this game is referred to as the \texttt{1vn} TGG. The target is fixed at the position $\x_T := (x_T,y_T) \in \mathbb{R}^2$, denoted by $T$. Each evader $E_i$, $i \in [n] := \{1,2,\ldots,n\}$, is described by its position vector $\x_i := (x_i,y_i) \in \mathbb{R}^2$, while the pursuer $P$ is described by its position vector $\x_P := (x_P,y_P) \in \mathbb{R}^2$. Accordingly, the global state of the game is given by $\X := (\x_P,\x_1,\ldots,\x_n) \in \mathbb{R}^{2n+2}$.}

	{An evader $E_i$ is said to invade the target if its position coincides with that of the target while the pursuer is away from the target, i.e., $\x_i=\x_T$ and $\|\x_P-\x_T\|>0$. An evader $E_i$ is said to be captured if its position coincides with that of the pursuer, i.e., $\x_i=\x_P$. At any time $t$, the set of evaders still not captured by the pursuer is termed the set of active evaders and denoted by $A(t)\subseteq[n]$. Throughout this work, we assume that an evader $E_i$ ceases further participation in the game once it is captured by the pursuer $P$ which continues against the remaining active evaders. This standard assumption \cite{garcia_multiple_2020} ensures regularity of the game evolution. The \texttt{1vn} TGG terminates under either of the following conditions: (i) at least one evader invades the target, or (ii) all evaders are captured by the pursuer. With this setup, we denote $\psi_i(\chg{\cdot})\in\mathbb S^1$ and $\theta(\chg{\cdot})\in\mathbb S^1$ as the control inputs of evader $E_i$ and the pursuer $P$, respectively. All players are assumed to be holonomic and have equal speeds{, which, without loss of generality, are taken to be unity}. Their motion in the two-dimensional Euclidean plane is governed by the simple-motion dynamics}
	\begin{equation}
		\begin{aligned}
			&\dot x_i(t) = \cos\psi_i(t), \quad \dot y_i(t)=\sin\psi_i(t), \quad  \forall i\in A(t),\\
			&\dot x_P(t) = \cos\theta(t), \quad \dot y_P(t)=\sin\theta(t).
		\end{aligned}
		\label{eq:dynamics}
	\end{equation}

\begin{assumption}[Asymmetric information]
	The information available to the players is asymmetric and is specified as follows:
	\begin{enumerate}
		\item Each evader $E_i$, $i\in[n]$, makes decisions based only on its local information, consisting of its own state $\x_i$, the pursuer state $\x_P$, and the target position $\x_T$. In particular, evader $E_i$ does not have reliable information about the states or future actions of the other evaders and therefore does not coordinate its decisions with them.
		\item The pursuer $P$ has access to the full multi-evader configuration $\X=(\x_P,\x_1,\ldots,\x_n)$ and knows that the evaders act in an uncoordinated manner.
		\item The evaders are unaware that the pursuer has the knowledge described in item 2.
	\end{enumerate}
\label{assumption}
\end{assumption}

Under Assumption \ref{assumption}, each evader rationally perceives its decision problem as a \texttt{1v1} TGG with the pursuer and is therefore modeled as acting according to the Nash strategy of that perceived local game {(Section~\ref{sec:evader_strategies})}, i.e., its perceived \texttt{1v1} optimal strategy. We refer to the resulting game with this asymmetric information structure as the \texttt{1vn} asymmetric {target-guarding} game (\texttt{1vn} aTGG).

\subsection{Evader Strategies}
\label{sec:evader_strategies}  
We briefly recall the classical \texttt{1v1} TGG \cite{isaacs_1965,basar_1998} involving a pursuer $P$ and an evader $E_i$. Consider a state of the game as shown in Figure~\ref{fig:1v1_value} where $E_i$ is active. Let $L_i$ denote the perpendicular bisector of the line segment joining $P$ and $E_i$. {Given a state $\X$, the evader dominance region of $E_i$ is the set of points that $E_i$ can reach strictly before the pursuer, namely the points on $E_i$'s side of $L_i$:}
\begin{equation}
	\mR_i(\X) := \{\x\in\R^2~\big|~\|\x-\x_i\|<\|\x-\x_P\|\}\chg{.}
	\label{eq:dom_evader}
\end{equation}
Given this geometry, the evader seeks to move toward the point $I_i$ on $L_i$ that is closest to the target $T$. The pursuer, anticipating this behavior, chooses to capture the evader at the same point $I_i$. These actions constitute the optimal strategies of the agents in the \texttt{1v1} TGG. The heading directions of $P$ and $E_i$ toward $I_i$ are denoted by $\thetas{i}$ and $\psis{i}$, respectively. {The signed distance from the target to $L_i$, taken positive on the pursuer's side, is termed the capture margin $V_i$ and is given by}
\begin{equation}
	\label{eq:value_def}
	V_i = \frac{\|\x_i-\x_T\|^2-\|\x_P-\x_T\|^2}{2\|\x_P-\x_i\|}.
\end{equation}
{When the target lies on the pursuer's side of $L_i$, $V_i$ equals the distance from $I_i$ to the target, i.e., the distance from the target at which the pursuer intercepts $E_i$.}
Note {that the} line $L_i$, the interception point $I_i$, the heading directions $\thetas{i}$ and $\psis{i}$, the capture margin $V_i$, and the associated dominance regions are {state-dependent} quantities. 

We emphasize that the resulting optimal strategies are \emph{state-feedback strategies}, i.e., at every state, both agents compute the point $I_i$ corresponding to the current state and move toward it. Furthermore, these strategies {remain optimal under} unilateral deviations \cite{isaacs_1965}. In particular, even if the pursuer deviates from its optimal strategy, the evader’s optimal response remains to move toward the instantaneous interception point $I_i$ determined by the current game state. Such a deviation by the pursuer effectively shifts the evader’s dominance region closer to the target. 

For multiple evaders, the dominance regions combine as follows. At time $t$, the combined evader dominance region is defined as
$$
\mR_E(\X(t))=\bigcup_{i\in A(t)}\mR_i(\X(t)),
$$
which is the set of all positions in $\R^2$ that some evader can reach strictly before the pursuer. Consequently, the pursuer dominance region is defined as
$$
\mR_P(\X(t))=\mR_E(\X(t))^c=\bigcap_{i\in A(t)}\mR_i(\X(t))^c,
$$
which is the set of all positions in $\R^2$ that the pursuer can reach at least as fast as every evader. Throughout the paper, the dominance region terms shall be used with the implicit dependence on time and state

\begin{figure}
	\centering
	\begingroup
	\tikzset{every picture/.style={scale=0.75}}
	\begin{tikzpicture}[scale=0.8]
	
	\tikzstyle{agent}=[circle,auto=center,draw,minimum size=5pt,inner sep=1,fill=blue!50]
	\tikzstyle{intercept}=[circle,auto=center,draw,minimum size=5pt,inner sep=1,fill=red!50]
	\tikzstyle{target}=[circle,auto=center,draw,minimum size=5pt,inner sep=1,fill=green!25 ]
	
	\node (t)[target] at (0,0) {};
	\node [below right=0.5pt of t] {\footnotesize $T$};
	\node (A) at (-5,1) {};
	\node [left=0.5pt of A] {\footnotesize $L_i$};
	\node (B) at (2,1) {};
	\node (p)[agent] at (-3,-2) {};
	\node [below=0.5pt of p] {\footnotesize $P$};
	\node (e)[agent] at (-3,4) {};
	\node [above right=0.5pt of e] {\footnotesize $E_i$};
	
	\draw[black,thick] (A) to (B);
	
	\node (i)[intercept] at (0,1) {};
	\node [above=0.5pt of i] {\footnotesize $I_i$};
	
	\draw[thin,black] (p) to (e);
	\draw[dashed,blue!50,->] (p) to (i);
	\draw[dashed,blue!50,->] (e) to (i);
	\draw[thin,black] (i) to (t);
	
	\node (itc) at (0,0.5) {};
	\node [right=0.5pt of itc] {\footnotesize $V_i$};
	\node (c) at (-3,1) {};
	\node [above left=0.5pt of c] {\footnotesize $C_i$};		
	
	\draw (-2.8,1) to (-2.8,0.8);
	\draw (-2.8,0.8) to (-3,0.8);
	\draw (0.2,1) to (0.2,0.8);
	\draw (0.2,0.8) to (0,0.8);
	\draw[->] (0.25,0.5) to (0,0.5);
	
	\draw[black!50] (p) to (-1.5,-2);
	\draw[black!50] (e) to (-1.5,4);
	\draw[blue!75,->] (-2.5,-2) arc (0:45:0.5);
	\node at (-2.3,-1.75) {\footnotesize $\theta_i^\star$};
	\draw[blue!75,->] (-2.5,4) arc (0:315:0.5);
	\node at (-3.7,4) {\footnotesize $\psi_i^\star$};
	
\end{tikzpicture}
	\endgroup
	\caption{Illustration of \texttt{1v1} TGG}
	\label{fig:1v1_value}
\end{figure}
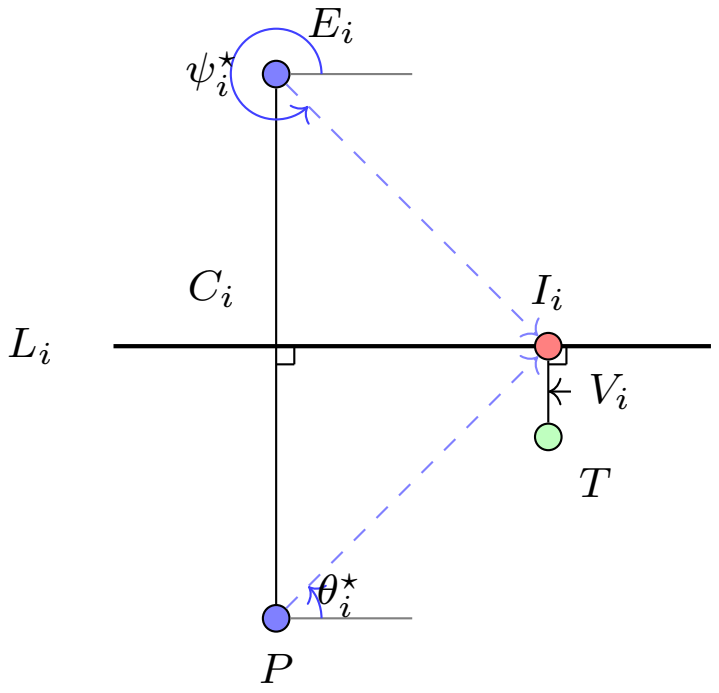

\begin{figure}
	\centering
	\begin{tikzpicture}[scale=0.75]
		\begin{scope}
			\fill[red!30, opacity=0.25] (-3.5,3.5) rectangle (3.5,0);
			\fill[blue!30, opacity=0.25] (0,-3.5) rectangle (3.5,3.5);
		\end{scope}
		 
		\node at (0,3.2) {$\mathcal{R}_1$};   
		\node at (3.2,0) {$\mathcal{R}_2$};   
		\node at (-2.8,-2.8) {$\mR_P$};
		
		\tikzstyle{agent}=[circle,auto=center,draw,minimum size=5pt,inner sep=1,fill=blue!50]
		\tikzstyle{intercept}=[circle,auto=center,draw,minimum size=5pt,inner sep=1,fill=red!50]
		\tikzstyle{target}=[circle,auto=center,draw,minimum size=5pt,inner sep=1,fill=green!25 ]
		
		\node (t)[target] at (-1,-1) {};
		\node [above right=0.5pt of t] {\footnotesize $T$};
		\node (A1) at (-3,0) {};
		\node [below right=0.5pt of A1] {\footnotesize $L_1$};
		\node (B1) at (3,0) {};
		\node (A2) at (0,-3) {};
		\node [above left=0.5pt of A2] {\footnotesize $L_2$};
		\node (B2) at (0,3) {};
		\node (p)[agent] at (-2,-2) {};
		\node [below=0.5pt of p] {\footnotesize $P$};
		\node (e1)[agent] at (-2,2) {};
		\node [above right=0.5pt of e1] {\footnotesize $E_1$};
		\node (e2)[agent] at (2,-2) {};
		\node [below=0.5pt of e2] {\footnotesize $E_2$};
		
		\draw[black,thick] (A1) to (B1);
		\draw[black,thick] (A2) to (B2);
		
		\node (i1)[intercept] at (-1,0) {};
		\node [above=0.5pt of i1] {\footnotesize $I_1$};
		\node (i2)[intercept] at (0,-1) {};
		\node [above right=0.5pt of i2] {\footnotesize $I_2$};
		
		\draw[dashed,blue!=50,->] (p) to (i1);
		\draw[dashed,blue!=50,->] (e1) to (i1);
		\draw[dashed,blue!=50,->] (p) to (i2);
		\draw[dashed,blue!=50,->] (e2) to (i2);
		
		\draw[dashed,black] (e1) to (-1,2);
		\draw[dashed,black] (e2) to (3,-2);
		\draw[dashed,black] (p) to (-1,-2);
		
		\draw[blue!75,->] (-1.5,2) arc (0:296.565:0.5);
		\node at (-2.7,2) {\footnotesize $\psi_1^\star$};
		\draw[blue!75,->] (2.5,-2) arc (0:153.435:0.5);
		\node at (2,-1.3) {\footnotesize $\psi_2^\star$};
		\draw[blue!75,->] (-1.5,-2) arc (0:26.565:0.5);
		\node at (-1.25,-1.85) {\footnotesize $\theta_2^\star$};
		\draw[blue!75,->] (-1,-2) arc (0:63.435:1);
		\node at (-1,-1.3) {\footnotesize $\theta_1^\star$};
	\end{tikzpicture}
	\caption{ Illustration of \texttt{1v2} aTGG}
	\label{fig:1v2}
\end{figure}
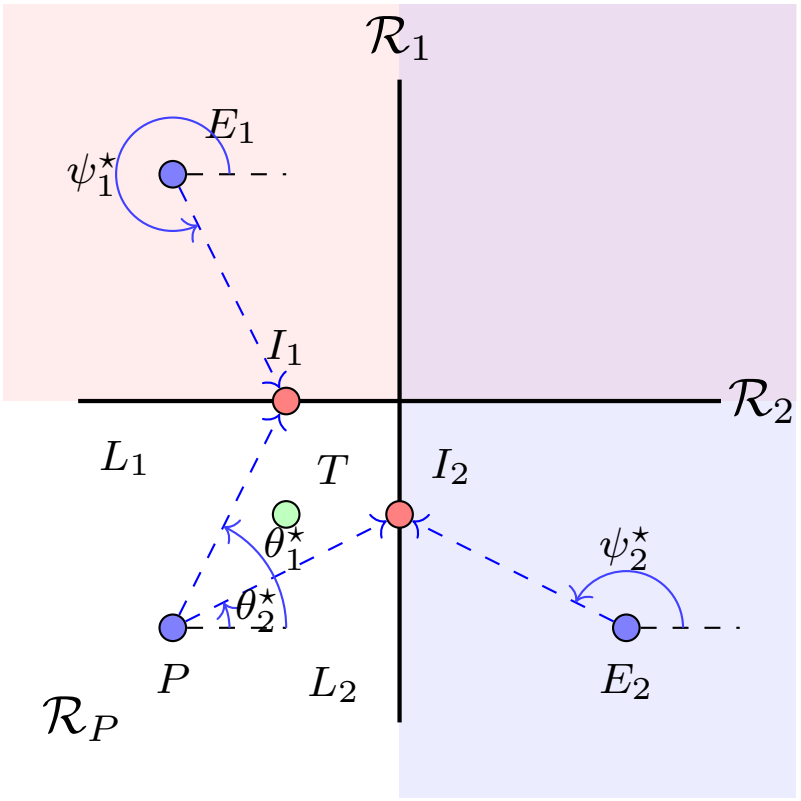
\subsection{Challenges in the \texttt{1vn} aTGG}
\label{subsec:1vn_challenges}

The {trade-off} faced by the pursuer can be illustrated through the particular case of a \texttt{1v2} aTGG (see Figure~\ref{fig:1v2}). At a given time and state, evaders $E_1$ and $E_2$ move towards their respective interception points $I_1$ and $I_2$. The pursuer cannot simultaneously head towards both interception points, and choosing a heading towards either one may result in a suboptimal response to the other evader. It must therefore select a heading that accounts for the threats posed by both evaders, {given the current configuration}. More generally, in a \texttt{1vn} aTGG, each active evader poses a distinct threat, requiring the pursuer to balance multiple competing evader-specific objectives. Furthermore, the threats evolve with the game geometry, {making a predetermined capture sequence ill-suited to} the {changing} game state.

 
\subsection{Problem Formulation}
\label{subsec:problem}

If the target initially lies in the combined evader dominance region, i.e., $\x_T\in\mR_E(\X(0))$, at least one active evader can reach the target strictly before the pursuer, regardless of the pursuer’s strategy. Hence, this paper considers the non-trivial case in which the target initially lies in the pursuer dominance region, i.e., $\x_T\in\mR_P(\X(0))$.

\begin{problem*}
	Consider the \texttt{1vn} aTGG with dynamics \eqref{eq:dynamics} under Assumption~\ref{assumption}, with $\x_T\in\mR_P(\X(0))$, wherein every active evader $E_i$, $i\in A(t)$, applies the state-feedback strategy $\psis{i}$. 
	Synthesize a {feedback pursuer strategy, real-time implementable at discrete sampling instants from the sampled state,} without prescribing a capture order a priori, such that the following requirements are satisfied:
	\begin{enumerate}[label=(P\arabic*)]
		\item \emph{Target safety:} no evader invades the target.
		\item \emph{Finite-time capture:} every evader is captured in finite time.
	\end{enumerate}
\end{problem*}

{The problem above formalizes questions (a)--(b) raised in Section~\ref{sec:introduction}. Its formulation relies on Assumption~\ref{assumption} through the evaders' compliance with $\psis{i}$. Section~\ref{subsec:robust} relaxes this requirement and shows that target safety (P1) can be retained when the evaders choose arbitrary headings.}

\subsection{Solution Approach}
\label{subsec:solution}

{As discussed in Section~\ref{sec:evader_strategies}, the evaders' headings are known functions of the game state and do not change in anticipation of the pursuer's choice. Consequently, at each state, the pursuer's decision reduces to choosing its own heading, and the effect of any candidate heading on the capture margin of every active evader can be predicted. We exploit this structure to address the problem in two stages:}
\begin{enumerate}[label=(S\arabic*)]
	\item {At each game state, identify the set $\Theta\subseteq\S^1$ of non-dominated pursuer headings that cannot be improved against one active evader without being worsened against another (Section~\ref{sec:pursuer_opt}).}
	\item {Select a single heading from $\Theta$ at each sampling instant, yielding a sampled-data feedback strategy that satisfies (P1) and (P2) (Sections~\ref{subsec:sd_controller}--\ref{subsec:ftcapture}).}
\end{enumerate}
	
\section{Pursuer Strategy Synthesis}
\label{sec:pursuer_opt}

{In this section, we identify the set of non-dominated pursuer headings, in line with (S1) of the solution approach. In Section~\ref{subsec:moop}, we introduce a threat function that quantifies the threat posed by each active evader $E_i$ at a given state, derive a closed-form expression for it, and show that it decreases strictly as the pursuer's heading moves away from $\thetas{i}$. In Section~\ref{subsec:pareto}, we use these threat functions as the objectives of a multi-objective optimization problem and characterize its Pareto-optimal solution set.}


\subsection{Threat Function of Evader $E_i$}
\label{subsec:moop}
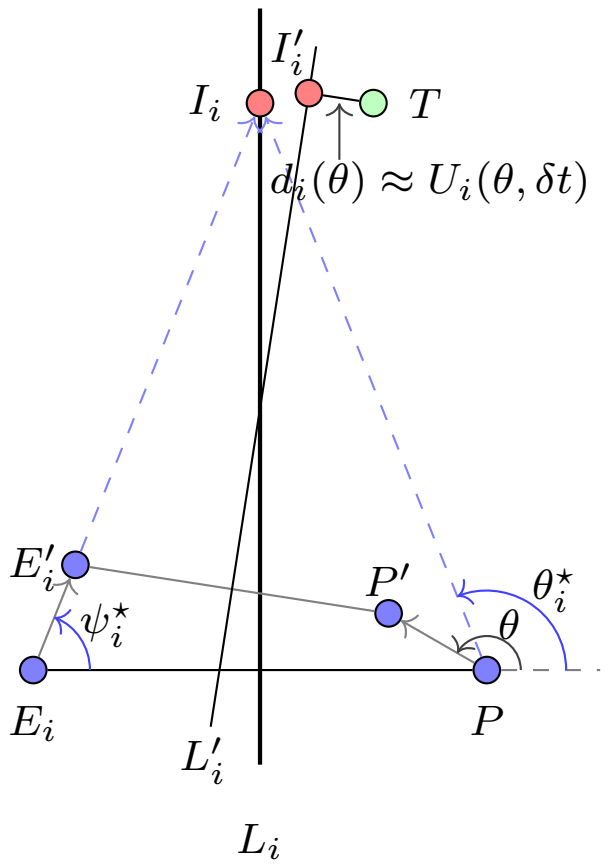
\begin{figure}
	\centering
	\begin{tikzpicture}[scale=0.75]

	\tikzstyle{agent}=[circle,auto=center,draw,minimum size=5pt,inner sep=1,fill=blue!50]
	\tikzstyle{intercept}=[circle,auto=center,draw,minimum size=5pt,inner sep=1,fill=red!50]
	\tikzstyle{target}=[circle,auto=center,draw,minimum size=5pt,inner sep=1,fill=green!25 ]

	\node (t)[target] at (1,5) {}; 
	\node [right=0.5pt of t] {\footnotesize $T$};
	\node (A) at (0,-1) {};
	\node [below=0.5pt of A] {\footnotesize $L_i$};
	\node (B) at (0,6) {};
	\draw[black,thick] (A) to (B);

	\node (p)[agent] at (2,0) {};
	\node [below=0.5pt of p] {\footnotesize $P$};
	\node (e)[agent] at (-2,0) {};
	\node [below=0.5pt of e] {\footnotesize $E_i$};
	\node at (-2,0.9) {\footnotesize $E_i'$};
	\node at (1.134,0.8) {\footnotesize $P'$};
	\node (e')[agent] at (-1.628,0.928) {};
	\node (p')[agent] at (1.134,0.5) {};

	\node (i)[intercept] at (0,5) {};
	\node [left=0.5pt of i] {\footnotesize $I_i$};

	\draw[thin,black] (p) to (e);
	\draw[dashed,blue!50,->] (p) to (i);
	\draw[dashed,blue!50,->] (e') to (i);
	\draw[black!50,->] (e) to (e');
	\draw[black!50,->] (p) to (p');
	\draw[black!50] (p') to (e');

	\draw (-0.435,-0.5) to (0.495,5.5);
	\node (i')[intercept] at (0.431,5.088) {};
	\node at (0.25,5.45) {\footnotesize $I_i'$};
	\draw (i') to (t);
	\node at (-0.5,-0.8) {\footnotesize $L_i'$};

	\draw[dashed,black!50] (p) to (3,0);
	\draw[black!75,->] (2.3,0) arc (0:150:0.3);
	\draw[blue!75,->] (2.7,0) arc (0:111.801:0.7);
	\node at (2.6,0.7) {\footnotesize $\theta_i^\star$};
	\node at (2.2,0.4) {\footnotesize $\theta$};
	\draw[blue!75,->] (-1.5,0) arc (0:68.198:0.5);
	\node at (-1.35,0.4) {\footnotesize $\psi_i^\star$};

	\draw [black!75,->] (0.7,4.5) to (0.7,5);
	\node at (1.5,4.3) {\footnotesize $d_i(\theta)\approx U_i(\theta,\delta t)$};

\end{tikzpicture}
	\caption{Illustration for Definition \ref{def:notations}}
	\label{fig:di_def}
\end{figure}

{In the \texttt{1v1} TGG, the capture margin $V_i$ serves as a natural indicator of the threat posed by evader $E_i$: the larger $V_i$, the safer the target. Since the evader’s state-feedback strategy is fixed, the evolution of the capture margin depends solely on the pursuer’s heading $\theta$. This effect is illustrated in Figure~\ref{fig:di_def}. At a given state, evader $E_i$ applies its strategy $\psis{i}$ to move toward its interception point $I_i$, while the pursuer applies an arbitrary heading $\theta$. Both agents maintain their headings for a short duration $\delta t$, moving to new positions $P'$ and $E_i'$, which results in an updated interception point $I_i'$ and a corresponding capture margin. We use this updated margin to define a threat function for each evader.}
\begin{definition}\label{def:notations}
	For each evader $E_i$, define $U_i:\S^1\times\R_+ \rightarrow \mathbb{R}$ as the resulting capture margin in the corresponding \texttt{1v1} interaction when the pursuer applies heading $\theta$ and evader $E_i$ follows strategy $\psis{i}$ over a $\delta t$ time interval, i.e.,
	\begin{equation}
		{U_i(\theta,\delta t)} = \frac{\|\x_i'-\x_T\|^2-\|\x_P'(\theta)-\x_T\|^2}{2\|\x_P'(\theta)-\x_i'\|},
	\end{equation}
	where $\x_P'(\theta)=\x_P(t)+\delta t\cdot e(\theta)$ and $\x_i'=\x_i(t)+\delta t\cdot e(\psis{i})$. Then, for some fixed $\delta t\in\R_+$, we define the function $d_i:\S^1\rightarrow\R$ as the {first-order} approximation of $U_i$ as
	\begin{equation}
		{d_i(\theta;\delta t)} = U_i(\theta,\delta t)\big|_{\delta t=0}+\delta t\cdot\partial_{\delta t}U_i(\theta,\delta t)\big|_{\delta t=0},
	\end{equation}
	where $\partial_{\delta t}$ denotes the partial derivative with respect to $\delta t$ {(Section~\ref{subsec:notation})}.
\end{definition}
{A larger value of $d_i$ indicates that $E_i$ is farther from reaching the target and therefore poses a lower threat. Hereafter, for brevity of notation, we suppress the dependence on $\delta t$ and write $d_i(\theta)$.}

The following theorem derives an expression for the threat function $d_i$ and establishes its key properties.

\begin{theorem}
	\label{theorem:concave}
	Consider a \texttt{1v1} TGG between an active evader $E_i$ and the pursuer $P$ {with $\x_T\in\mR_P$}. Let $\thetas{i}$ and $\psis{i}$ denote {the headings of $P$ and $E_i$ toward the interception point $I_i$ (Section~\ref{sec:evader_strategies})}. Then the following statements hold:
	\begin{enumerate}[label=(\alph*)]
		\item {For every $\theta\in\S^1$, the} function $d_i$ is given by
		\begin{equation}
			d_i(\theta) = V_i - \delta t\frac{\|I_i-\x_P\|}{\|\x_P-\x_i\|}\bigl(1-\cos(\theta-\thetas{i})\bigr),
			\label{eq:di_value}
		\end{equation}
		\item The function $d_i$ {depends on $\theta$ only through $ad(\theta,\thetas{i})$ and is strictly decreasing in it}, i.e., {for all $\theta_1,\theta_2\in\S^1$,} $ad(\theta_1,\thetas{i})<ad(\theta_2,\thetas{i})$ implies $d_i(\theta_1)>d_i(\theta_2)$. In particular, $\thetas{i}$ uniquely maximizes $d_i$.
	\end{enumerate}
\end{theorem}
\begin{proof}
	To prove item (a), we first denote $N(\theta,\delta t):=\|\x_i'-\x_T\|^2-\|\x_P'(\theta)-\x_T\|^2$ and $D(\theta,\delta t):=2\|\x_P'(\theta)-\x_i'\|$ as the numerator and denominator of $U_i(\theta,\delta t)$; see Definition \ref{def:notations}. Further, let $N_0:=N\big|_{\delta t=0} = \|\x_i-\x_T\|^2-\|\x_P-\x_T\|^2$ and $D_0:=D\big|_{\delta t=0} = 2\|\x_P-\x_i\|$. Note that $V_i=\frac{N_0}{D_0}$.
	
	The partial derivative of $N$ {evaluated at} $\delta t=0$ results in
	\begin{equation}
		\begin{aligned}
			\partial_{\delta t}N\big|_{\delta t=0}&= 2(\x_i'-\x_T)^\top\partial_{\delta t}\x_i'\big|_{\delta t=0}\\
			&\qquad\qquad-2(\x_P'(\theta)-\x_T)^\top \partial_{\delta t}\x_P'(\theta)\big|_{\delta t=0}\\
			&=2(\x_i-\x_T)^\top e(\psis{i}) -2(\x_P-\x_T)^\top e(\theta).
		\end{aligned}
	\end{equation}
	Similarly, the partial derivative of $D$ {evaluated at} $\delta t=0$ results in
	\begin{equation}
		\begin{aligned}
			\partial_{\delta t}D\big|_{\delta t=0}&= 2\tfrac{(\x_P'(\theta)-\x_i')^\top}{\|\x_P'(\theta)-\x_i'\|}(\partial_{\delta t}\x_P'(\theta)-\partial_{\delta t}\x_i')\big|_{\delta t=0} \\
			&= 2\hat{PE_i}^\top (e(\theta)-e(\psis{i})),
		\end{aligned}
	\end{equation}
	where $\hat{PE_i}:=\frac{\x_P-\x_i}{\|\x_P-\x_i\|}$. Then the partial derivative of $U_i$ {evaluated at} $\delta t=0$ is given as
	\begin{equation}
		\begin{aligned}
			\partial_{\delta t}U_i\big|_{\delta t=0}&=\frac{\partial_{\delta t}N\big|_{\delta t=0}D_0-\partial_{\delta t}D\big|_{\delta t=0}N_0}{D_0^2}\\
			&= q_i+Q_i^\top e(\theta),
		\end{aligned}
	\end{equation}
	where $q_i:=\frac{1}{\|\x_P-\x_i\|}\left(\x_i-\x_T+V_i\frac{\x_P-\x_i}{\|\x_P-\x_i\|}\right)^\top e(\psis{i})$ and $Q_i{:=}\frac{1}{\|\x_P-\x_i\|}\left(\x_T-\x_P-V_i\frac{\x_P-\x_i}{\|\x_P-\x_i\|}\right)$. 
	{Since $I_i$ is the orthogonal projection of $\x_T$ onto $L_i$ and $\hat{PE_i}$ is the unit normal to $L_i$ pointing toward the pursuer's side, the definition of the signed capture margin gives} $I_i=\x_T-V_i\hat{PE_i}$. Thus, we have $q_i=\frac{1}{\|\x_P-\x_i\|}\left( \x_i-I_i \right)^\top e(\psis{i})$, and $Q_i=\frac{1}{\|\x_P-\x_i\|}\left( I_i-\x_P \right)$. Note that $(\x_i-I_i)$ and $e(\psis{i})$ are vectors pointing in opposite directions, and $Q_i$ is a vector directed from $P$ to $I_i$ thus representing the heading direction $\thetas{i}$. Then, we have
	$$
	\partial_{\delta t}U_i\big|_{\delta t=0} = -\frac{\|I_i-\x_i\|}{\|\x_P-\x_i\|}+\frac{\|I_i-\x_P\|}{\|\x_P-\x_i\|}\cos(\theta-\thetas{i}).
	$$
	Since $\|I_i-\x_P\|=\|I_i-\x_i\|$, $U_i(\theta,\delta t)\big|_{\delta t=0}=V_i$, substituting into Definition \ref{def:notations} yields $d_i(\theta)$ given in \eqref{eq:di_value}, proving item (a). 
	
	To prove item (b), note that $I_i$ lies on $L_i$ and that the distance from $\x_P$ to $L_i$ is $\tfrac12\|\x_P-\x_i\|>0$. Hence $\|I_i-\x_P\|\ge\tfrac12\|\x_P-\x_i\|$, and therefore $\delta t\tfrac{\|I_i-\x_P\|}{\|\x_P-\x_i\|}\ge\delta t/2>0$. Moreover, $\cos(\theta-\thetas{i})=\cos\bigl(ad(\theta,\thetas{i})\bigr)$, and $\cos$ is strictly decreasing on $[0,\pi]$. It follows from \eqref{eq:di_value} that $d_i(\theta)$ is strictly decreasing in $ad(\theta,\thetas{i})$ and is uniquely maximized at $ad(\theta,\thetas{i})=0$, i.e., at $\theta=\thetas{i}$.
\end{proof}

\begin{remark}
	{Since $d_i$ is the first-order expansion of $U_i$ in $\delta t$, we have $U_i-d_i=O(\delta t^2)$. Moreover, since $\delta t$ enters \eqref{eq:di_value} only through a positive factor, the ordering in Theorem~\ref{theorem:concave}(b), and hence the Pareto-optimal set in Theorem~\ref{theorem:ne}, is independent of $\delta t$.}
\end{remark}

\subsection{Multi-Objective Optimization}
\label{subsec:pareto}
{At a given state, let $A$ denote the set of active evaders.} Since larger values of $d_i(\theta)$ indicate a lower threat from evader $E_i$, the pursuer seeks a heading that simultaneously maximizes all $d_i(\theta)$, $i\in A$. Accordingly, the pursuer’s decision problem at a given state can be formulated as the following multi-objective optimization problem (MOOP):
	\begin{equation}
		\max\limits_{\theta\in\S^1} d(\theta),\qquad {d(\theta):=\col\{d_i(\theta)\}_{i\in A}},
		\label{eq:moop2}
	\end{equation}
	where each objective quantifies the effectiveness of the pursuer’s heading against  an individual evader.

{By Theorem~\ref{theorem:concave}(b), each objective $d_i$ attains a unique maximum at $\thetas{i}$. However, since these maximizers generally differ, the pursuer cannot simultaneously achieve the maximum of every objective. This necessitates a trade-off among the competing objectives, for which Pareto optimality provides a natural solution concept.} To formalize this notion, we first define the objective space as
\begin{equation}
	\mathcal{D} := \{\, y \in {\mathbb{R}^{|A|}} \mid \exists\, \theta \in \S^1 \text{ such that } d(\theta) = y \,\}.
\end{equation}
Consider two vectors $d(\theta_1)$ and $d(\theta_2)$ in this space. We say that $d(\theta_1)$ is \textit{dominated} by $d(\theta_2)$ if $d_i(\theta_1) \leq d_i(\theta_2)$ for all $i \in A$, with strict inequality for at least one $i \in A$. A vector $d(\theta_1)$ is said to be \textit{{non-dominated}} if there does not exist any $\theta \in \S^1$ such that $d(\theta)$ dominates $d(\theta_1)$. The set of all {non-dominated} vectors in the objective space forms the \textit{Pareto frontier}. The set of all $\theta \in \S^1$ that map to the Pareto frontier {is} termed the \textit{Pareto{-}optimal solutions} of the MOOP \eqref{eq:moop2}.
\begin{corollary}\label{cor:single_pareto}
	{For every $i\in A$, the heading $\thetas{i}$ is a Pareto-optimal solution of the MOOP \eqref{eq:moop2}.}
\end{corollary}
\begin{proof}
	Suppose for contradiction that $\thetas{i}$ is a dominated strategy. Then there exists a distinct $\theta'\in\S^1$ such that $d(\theta')$ dominates $d(\thetas{i})$. This implies $d_i(\theta')\ge d_i(\thetas{i})$, and since $\thetas{i}$ uniquely maximizes $d_i$ by Theorem \ref{theorem:concave}(b), we get $\theta'=\thetas{i}$ which is a contradiction.
\end{proof}
{To characterize the full set of Pareto-optimal solutions,} we make the following assumption.
\begin{assumption}
	\label{assumption:pi_maxrange}
	The optimal pursuer headings $\thetas{i}$, $i\in A$, lie in an open semicircle of $\S^1$, i.e., there exists ${\beta}\in\S^1$ such that
	$$
	ad(\thetas{i},{\beta})<\tfrac{\pi}{2}\qquad \forall i\in A.
	$$
\end{assumption}
{Geometrically, Assumption~\ref{assumption:pi_maxrange} requires all interception points $I_i$, $i\in A$, to lie} strictly on one side of the line through the pursuer perpendicular to ${\beta}$. Under this assumption, measuring headings counterclockwise from the boundary direction ${\beta}-\pi/2$ places every $\thetas{i}$ in the open interval $(0,\pi)$. This induces a consistent ordering of the headings. With this ordering, let 
\begin{equation}
	m:= \argmin\limits_{i\in A}\thetas{i}
	\quad \text{and} \quad
	M:= \argmax\limits_{i\in A}\thetas{i},
	\label{eq:thetam_defs}
\end{equation}
and $\phi:=\thetas{M}-\thetas{m}<\pi$. Then 
\begin{equation}
	\Theta:=[\thetas{m},\thetas{M}] \label{eq:paropt}
\end{equation}
is the smallest arc containing all the headings, and $\phi=ad(\thetas{m},\thetas{M})$. 

In the \texttt{1vn} aTGG, the pursuer interacts with all active evaders simultaneously. Each pairwise \texttt{1v1} TGG between $P$ and $E_i$ defines an interception point $I_i$ and a corresponding optimal pursuer heading $\thetas{i}$ directed from $P$ towards $I_i$. These headings, which generally differ across evaders, are represented by the unit vectors $\hat I_i$ on a circle centred at the pursuer (Figure~\ref{fig:pareto_geometry}). By Theorem~\ref{theorem:concave}(b), each objective $d_i$ is strictly decreasing in the angular distance $ad(\theta,\thetas{i})$. Thus, comparing headings with respect to each evader reduces to comparing their angular distances from the corresponding $\thetas{i}$. We first establish two lemmas concerning angular distances.
\begin{figure}
	\centering
	\resizebox{0.25\textwidth}{!}{\begin{tikzpicture}[scale=0.5,transform shape]

	\tikzstyle{pursuer}=[circle,auto=center,draw,minimum size=5pt,inner sep=1,fill=red!50]
	\tikzstyle{intercept}=[circle,auto=center,draw,minimum size=5pt,inner sep=1,fill=green!25 ]
	\tikzstyle{evader}=[circle,auto=center,draw,minimum size=5pt,inner sep=1,fill=blue!50 ]

	\filldraw[color=black!60, fill=blue!5!white, thick] (0,0) circle (3);


	\node (p)[pursuer] at (0,0) {};
	\node [below left=0.5 pt of p] {\Large $P$};
	\node (i1)[evader] at (2.598,1.5) {};
	\node [right=0.5 pt of i1] {\Large $\hat I_m$};
	\node (i2)[evader] at (1.5,2.598) {};
	\node [above right=0.5 pt of i2] {\Large $\hat I_k$};
	\node (in)[evader] at (-1.5,2.598) {};
	\node [above left=0.5 pt of in] {\Large $\hat I_M$};
	\node (x) at (3.5,0) {};
	\node [below=0.5pt of x] {\Large $x$};

	\draw[black!75,->] (p) to (x);
	\draw[dashed,blue!75,->] (p) to (i1);
	\draw[dashed,blue!75,->] (p) to (i2);
	\draw[dashed,blue!75,->] (p) to (in);

	\draw[dashed,blue!50] (0.5,0.866) arc (60:120:1);
	\draw[dashed,blue!50] (0.75,1.3) arc (60:30:1.5);
	\draw[black!75,->] (.4,0) arc (0:30:.4);
	\node at (0.5,-0.3) {\Large $\theta_m^\star$};
	\draw[black!75,->] (.8,0) arc (0:60:.8);
	\node at (0.95,0.4) {\Large $\theta_k^\star$};
	\draw[black!75,->] (1.2,0) arc (0:120:1.2);
	\node at (.5,1.35) {\Large $\theta_M^\star$};

\end{tikzpicture}}
	\caption{Game geometry}
	\label{fig:pareto_geometry}
\end{figure}
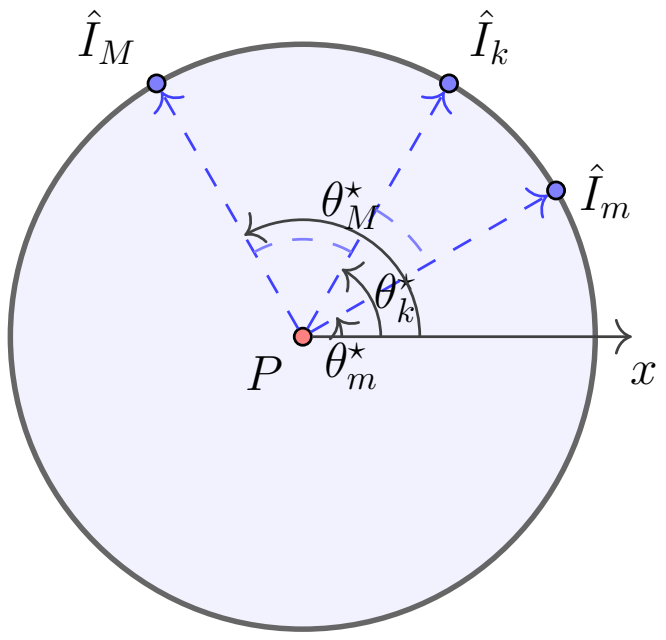
\begin{lemma}
	\label{lemma:ad_inequality}
	The angular distance function $ad$ defined in \eqref{eq:theta_def} satisfies the inequality
	$$
	ad(\theta_1,\theta_2)\le ad(\theta_1,\theta_3)+ad(\theta_3,\theta_2)
	$$
	for all $\theta_1,\theta_2,\theta_3\in\S^1$. 
\end{lemma}
\begin{proof}
	The function $ad$ can be written as $ad(\theta_1,\theta_2)=\min_{k\in\mathbb Z}|\theta_1-\theta_2+2\pi k|$. For any $k_1,k_2\in\mathbb Z$, using the triangle inequality on $\R$, we have
	\begin{equation*}
		\begin{aligned}
			ad(\theta_1,\theta_2) &\le |\theta_1-\theta_2+2(k_1+k_2)\pi| \\
			&\le |\theta_1-\theta_3+2k_1\pi|+|\theta_3-\theta_2+2k_2\pi|.
		\end{aligned}
	\end{equation*}
	Minimizing the RHS over $k_1$ and $k_2$, we get the desired result. 
\end{proof}
\begin{lemma}
	\label{lemma:ad_lemma}
	Suppose Assumption \ref{assumption:pi_maxrange} holds, and let $\thetas{m}$ and $\thetas{M}$ be defined as in \eqref{eq:thetam_defs}. Then, for any $\theta\in\S^1$,
	$$
	ad(\theta,\thetas{m})+ad(\theta,\thetas{M})\ge\phi,
	$$
	with equality if and only if $\theta\in[\thetas{m},\thetas{M}]$.
\end{lemma}
\begin{proof}
	Consider $\theta:=\thetas{m}+s$ with $s\in[0,2\pi)$. By definition, we have $\thetas{M}=\thetas{m}+\phi$. Then
	\begin{equation}
		\begin{aligned}
			ad(\theta,\thetas{m})&=\min\{s,2\pi-s\},\\
			ad(\theta,\thetas{M})&=\min\{|s-\phi|,2\pi-|s-\phi|\}.
		\end{aligned}
	\end{equation}
	If $s\in[0,\phi]$, then $s\le\phi<\pi$, resulting in $ad(\theta,\thetas{m})=s$ and $ad(\theta,\thetas{M})=\phi-s$. Then, we have $ad(\theta,\thetas{m})+ad(\theta,\thetas{M})=\phi$. 
	
	Next, consider the case that $s\in(\phi,2\pi)$, where $|s-\phi|=s-\phi$. Then the sum $ad(\theta,\thetas{m})+ad(\theta,\thetas{M})$ can take four possible values: 
	\begin{enumerate}
		\itemsep 0pt
		\item $s+s-\phi=2s-\phi$,
		\item $s+2\pi-s+\phi=2\pi+\phi$,
		\item $2\pi-s+s-\phi=2\pi-\phi$, and
		\item $2\pi-s+2\pi-s+\phi=4\pi-2s+\phi$.
	\end{enumerate}
	In all of these cases, $ad(\theta,\thetas{m})+ad(\theta,\thetas{M})>\phi$, thus proving the result.
\end{proof}

\begin{theorem}
	Consider the \texttt{1vn} aTGG and let Assumption \ref{assumption:pi_maxrange} hold. Then $\Theta$ is the set of Pareto\chg{-}optimal solutions for the MOOP \eqref{eq:moop2}. 
	\label{theorem:ne}
\end{theorem}
\begin{proof}
	Using Theorem \ref{theorem:concave} (b), we have that $d_i(\theta)\ge d_i(\theta')$ if and only if $ad(\theta,\thetas{i})\le ad(\theta',\thetas{i})$. By the definition of Pareto dominance, $d(\theta)$ dominates $d(\theta')$ if and only if
	\begin{equation}
		ad(\theta,\thetas{i})\le ad(\theta',\thetas{i}), \quad \forall i\in A \label{eq:theta_dom}
	\end{equation}
	with strict inequality for some $j\in A$. Denote $s_i:=\thetas{i}-\thetas{m}\in[0,\phi]$. For any heading $\thetas{m}+s$ with $s\in[0,\phi]$, we have $|s-s_i|\le \phi<\pi$, resulting in 
	\begin{equation}
		ad(\thetas{m}+s,\thetas{i})=|s-s_i|. \label{eq:s_diff}
	\end{equation}
	For $i=m,M$, this yields $ad(\thetas{i},\thetas{m})=s_i$ and $ad(\thetas{i},\thetas{M})=\phi-s_i$.
	
	Now, to prove that the set of heading directions $[\thetas{m},\thetas{M}]$ {is} indeed Pareto{-}optimal, we need to show that (i) every heading outside the arc is dominated; and (ii) no heading within the arc is dominated. 
	
	\textbf{Step i:} Every heading outside the arc is dominated. \\
	Consider an arbitrary heading $\theta'\notin[\thetas{m},\thetas{M}]$ and denote $s_m':=ad(\theta',\thetas{m})$ and $s_M':=ad(\theta',\thetas{M})$. By Lemma \ref{lemma:ad_lemma}, $s_m'+s_M'>\phi$. With $s_m',\ s_M',\ \phi\ge 0$, we have $\max\{0,\phi-s_M'\}\le\min\{s_m',\phi\}$. Then, we choose
	\begin{equation}
		s\in[\max\{0,\phi-s_M'\},\min\{s_m',\phi\}]
	\end{equation}
	and set $\bar\theta:=\thetas{m}+s\in[\thetas{m},\thetas{M}]$. Fix some $i\in A$ and first consider the case that $s_i\le s$. From Lemma \ref{lemma:ad_inequality}, we have $s_m'\le ad(\theta',\thetas{i})+ad(\thetas{i},\thetas{m})=ad(\theta',\thetas{i})+s_i$. Using $s\le s_m'$ and \eqref{eq:s_diff},
	$$
	ad(\theta',\thetas{i})\ge s_m'-s_i\ge s-s_i=ad(\bar\theta,\thetas{i}).
	$$
	Then, in the case that $s_i>s$, from Lemma \ref{lemma:ad_inequality}, we have $s_M'\le ad(\theta',\thetas{i})+ad(\thetas{i},\thetas{M})=ad(\theta',\thetas{i})+\phi-s_i$. Using $\phi-s\le s_M'$,
	$$
	ad(\theta',\thetas{i})\ge s_M'+s_i-\phi\ge s_i-s=ad(\bar\theta,\thetas{i}). 
	$$
	So, we have that $ad(\theta',\thetas{i})\ge ad(\bar\theta,\thetas{i})$ for all $i\in A$. Finally, $ad(\bar\theta,\thetas{m})=s\le s_m'$ and $ad(\bar\theta,\thetas{M})=\phi-s\le s_M'$. If both the equalities hold, then $s_m'+s_M'=\phi$ which contradicts Lemma \ref{lemma:ad_lemma}. Hence, at least one inequality is strict. By \eqref{eq:theta_dom}, {it follows that} $d(\bar\theta)$ dominates $d(\theta')$.
	
	\textbf{Step ii:} No heading in the arc is dominated.\\
	Let $\theta=\thetas{m}+r$ with $r\in[0,\phi]$ and let $\theta':=\thetas{m}+r'\neq\theta$ with {$r'\in[0,2\pi)$}. By \eqref{eq:s_diff}, $ad(\theta,\thetas{m})=r$ and $ad(\theta,\thetas{M})=\phi-r$. First, consider the case that $r'\in[0,\phi]$. From \eqref{eq:s_diff}, we have $ad(\theta',\thetas{m})=r'$ and $ad(\theta',\thetas{M})=\phi-r'$. Since $\theta\neq\theta'$, we have either $r>r'$ or $r<r'$. Thus we either have $ad(\theta,\thetas{m})=r>r'=ad(\theta',\thetas{m})$ and $ad(\theta,\thetas{M})=\phi-r<\phi-r'=ad(\theta',\thetas{M})$, or $ad(\theta,\thetas{m})=r<r'=ad(\theta',\thetas{m})$ and $ad(\theta,\thetas{M})=\phi-r>\phi-r'=ad(\theta',\thetas{M})$. 
	
	Now, consider the case that $r'>\phi$, then from Lemma \ref{lemma:ad_lemma}, we have
	$$
	ad(\theta',\thetas{m})+ad(\theta',\thetas{M})>\phi=ad(\theta,\thetas{m})+ad(\theta,\thetas{M}),
	$$
	which gives $ad(\theta',\thetas{j})>ad(\theta,\thetas{j})$ for some $j\in\{m,M\}$. In either of the above cases, $\theta'$ is strictly farther than $\theta$ from $\thetas{j}$ for some $j\in\{m,M\}$. From \eqref{eq:theta_dom}, {it follows that} $d(\theta')$ does not dominate $d(\theta)$. 
	Thus, $[\thetas{m},\thetas{M}]$ is the set of Pareto-optimal solutions for the MOOP \eqref{eq:moop2}. 
\end{proof}

\section{Sampled-Data Pursuer Synthesis and Guarantees}
\label{sec:sampled_data}

{Although Section~\ref{sec:pursuer_opt} characterizes the Pareto-optimal set $\Theta$, an arbitrary choice from $\Theta$ need not guarantee target safety or eventual capture. Indeed, while $\Theta$ is derived from the threat functions $d_i$, it is characterized solely by the local optimal headings $\thetas{i}$ and does not account for the evaders' actual proximity to the target. Moreover, on physical robots, sensing and control updates occur only at discrete instants set by the sensor and onboard-computer rates, while the agents move continuously. We therefore work in a sampled-data setting: at each sampling instant, every active evader recomputes its perceived \texttt{1v1} optimal heading $\psis{i}$ from the sampled state, the pursuer selects a Pareto-optimal heading, and all agents hold their headings over the ensuing interval. Within this setting, we design a closed-form selection rule for the pursuer that incorporates the evaders' distances to the target and selects a Pareto-optimal heading that guarantees (P1) and (P2), provided the capture radius exceeds twice the per-step travel distance. We formalize the sampled-data setup and the pursuer strategy in Section~\ref{subsec:sd_controller}, prove target safety in Section~\ref{subsec:safety}, and prove finite-time capture in Section~\ref{subsec:ftcapture}. In Section~\ref{subsec:robust}, we relax Assumption~\ref{assumption} to permit deviations from $\psis{i}$ and present an augmented strategy that maintains target safety.}

\subsection{Sampled-Data Framework and Pursuer Strategy}
\label{subsec:sd_controller}
{Fix a sampling period $\Delta t>0$, let $t_k:=k\Delta t$, and denote the sampled state at $t_k$ by $\X^k:=\X(t_k)$. Under zero-order hold, each agent maintains its heading over $[t_k,t_{k+1})$. Capture and target invasion are evaluated sequentially at each sampling instant $t_k$, replacing the continuous coincidence conditions of Section~\ref{sec:prel_prob}:
\begin{enumerate}
	\item \textbf{Capture:} Given a capture radius $\rho>0$, every evader $E_i$ satisfying $\|\x_i^k-\x_P^k\|\le\rho$ is removed, leaving the active evader set $A^k\subseteq[n]$.
	\item \textbf{Target invasion:} Invasion is declared if $\|\x_i^k-\x_T\|\leq\Delta t$ for any remaining evader $i\in A^k$. Because unit-speed evaders travel at most $\Delta t$ over one sampling period, this $\Delta t$-neighborhood prevents undetected target overshoot between samples.
\end{enumerate}
All guarantees in this section hold with respect to these sampled-data rules. Finally, requiring $\rho>2\Delta t$ ensures that, for any active evader $E_i$, neither $P$ nor $E_i$ can reach the instantaneous interception point within a single sampling interval under their local \texttt{1v1} optimal headings.}

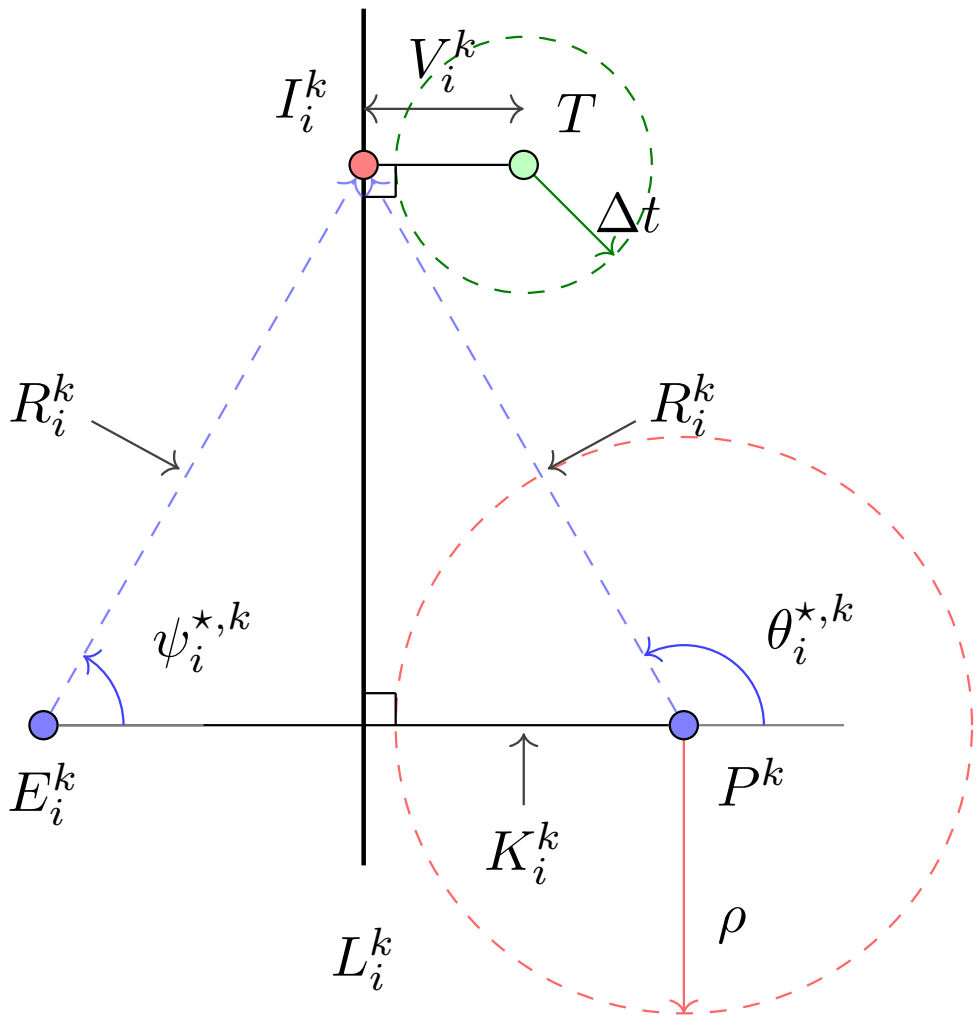
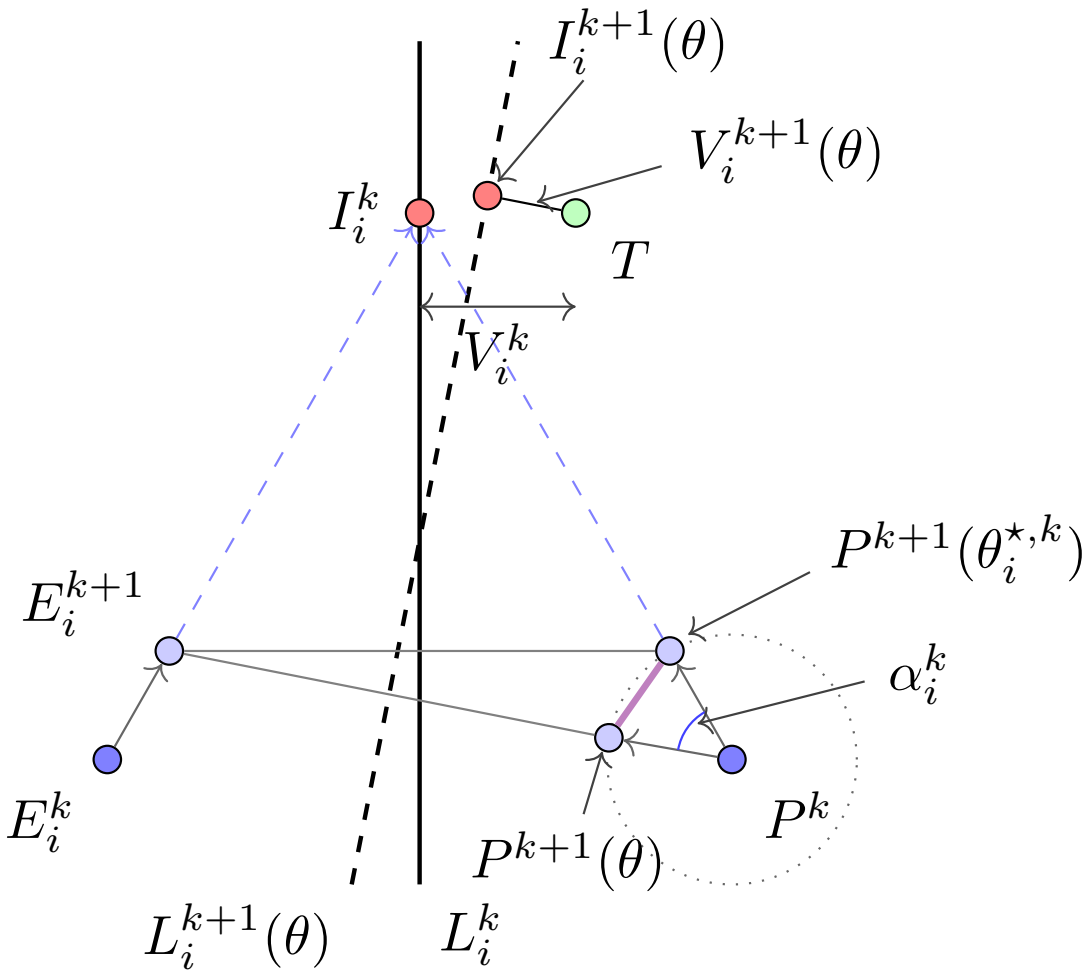
\begin{figure}[t]
	\centering
	\begin{subfigure}[b]{0.75\linewidth}
		\centering
		\resizebox{\linewidth}{!}{\begin{tikzpicture}[scale=1,  font=\normalsize]
	
	\tikzstyle{agent}=[circle,auto=center,draw,minimum size=5pt,inner sep=1,fill=blue!50]
	\tikzstyle{intercept}=[circle,auto=center,draw,minimum size=5pt,inner sep=1,fill=red!50]
	\tikzstyle{target}=[circle,auto=center,draw,minimum size=5pt,inner sep=1,fill=green!25 ]
	
	\draw[dashed,red!60] (2,0) circle (1.8);
	\draw[red!60,->] (2,0) to (2,-1.8);
	\node at (2.3,-1.25) {  $\rho$};
	\draw[dashed,green!50!black] (1,3.5) circle (0.8);
	\draw[green!50!black,->] (1,3.5) to (1.566,2.934);
	\node at (1.65,3.2) {  $\Delta t$};
	
	\node (A) at (0,-1) {};
	\node [below=0.5pt of A] {  $L_i^k$};
	\node (B) at (0,4.6) {};
	\draw[black,thick] (A) to (B);
	
	\node (t)[target] at (1,3.5) {};
	\node [above right=0.5pt of t] {  $T$};
	\node (p)[agent] at (2,0) {};
	\node [below right=0.5pt of p] {  $P^k$};
	\node (e)[agent] at (-2,0) {};
	\node [below=0.5pt of e] {  $E_i^k$};
	\node (i)[intercept] at (0,3.5) {};
	\node [above left=0.5pt of i] {  $I_i^k$};
	
	\draw[thin,black] (p) to (e);
	\draw[dashed,blue!50,->] (p) to (i);
	\draw[dashed,blue!50,->] (e) to (i);
	\draw[thin,black] (i) to (t);
	
	\draw (0,0.2) to (0.2,0.2);
	\draw (0.2,0.2) to (0.2,0);
	\draw (0,3.3) to (0.2,3.3);
	\draw (0.2,3.3) to (0.2,3.5);
	
	\node at (2,2) {  $R_i^k$};
	\draw[black!75,->] (1.7,1.9) to (1.15,1.6);
	\node at (1,-0.8) {  $K_i^k$};
	\draw[black!75,->] (1,-0.5) to (1,-0.05);
	\draw[<->,black!75] (0,3.85) to (1,3.85);
	\node at (0.5,4.15) {  $V_i^k$};
	\node at (-2,2) {  $R_i^k$};
	\draw[black!75,->] (-1.7,1.9) to (-1.15,1.6);
	
	\draw[black!50] (p) to (3,0);
	\draw[black!50] (e) to (-1,0);
	\draw[blue!75,->] (2.5,0) arc (0:119.745:0.5);
	\node at (2.8,0.6) {  $\theta_i^{\star,k}$};
	\draw[blue!75,->] (-1.5,0) arc (0:60.255:0.5);
	\node at (-1.0,0.55) {  $\psi_i^{\star,k}$};
	
\end{tikzpicture}}
		\caption{Sampled state at $t_k$}
		\label{fig:sd_state}
	\end{subfigure} \\[3ex]
	\begin{subfigure}[b]{0.85\linewidth}
		\centering
		\resizebox{\linewidth}{!}{\begin{tikzpicture}[scale=1, font=\normalsize]
	
	\tikzstyle{agent}=[circle,auto=center,draw,minimum size=5pt,inner sep=1,fill=blue!50]
	\tikzstyle{agentnext}=[circle,auto=center,draw,minimum size=5pt,inner sep=1,fill=blue!20]
	\tikzstyle{intercept}=[circle,auto=center,draw,minimum size=5pt,inner sep=1,fill=red!50]
	\tikzstyle{target}=[circle,auto=center,draw,minimum size=5pt,inner sep=1,fill=green!25 ]
	
	\draw[dotted,black!60] (2,0) circle (0.8);
	
	\draw[black,thick] (0,-0.8) to (0,4.6);
	\node[anchor=north west] at (0,-0.8) {  $L_i^k$};
	
	\draw[black,thick,dashed] (-0.435,-0.8) to (0.630,4.6);
	\node[anchor=north east] at (-0.435,-0.8) {  $L_i^{k+1}(\theta)$};
	
	\node (p)[agent] at (2,0) {};
	\node [below right=0.5pt of p] {  $P^k$};
	\node (e)[agent] at (-2,0) {};
	\node [below left=0.5pt of e] {  $E_i^k$};
	
	\node (e1)[agentnext] at (-1.603,0.695) {};
	\node at (-2.15,1.0) {  $E_i^{k+1}$};
	\node (ps)[agentnext] at (1.603,0.695) {};
	\node (pt)[agentnext] at (1.212,0.139) {};
	
	\draw[black!60,->] (e) to (e1);
	\draw[black!60,->] (p) to (ps);
	\draw[black!60,->] (p) to (pt);
	
	\draw[very thick,violet!50!] (ps) to (pt);
	
	\draw[blue!75] (2,0) ++(119.745:0.35) arc (119.745:170:0.35);
	\node at (3.2,0.55) {  $\alpha_i^k$};
	\draw[black!75,->] (2.85,0.5) to (1.78,0.23);
	
	\node at (3.45,1.35) {  $P^{k+1}(\theta_i^{\star,k})$};
	\draw[black!75,->] (2.5,1.2) to (1.72,0.8);
	\node at (0.95,-0.65) {  $P^{k+1}(\theta)$};
	\draw[black!75,->] (1.05,-0.35) to (1.17,0.05);
	
	\draw[thin,black!50] (ps) to (e1);
	\draw[thin,black!50] (pt) to (e1);
	
	\node (t)[target] at (1,3.5) {};
	\node at (1.35,3.2) {  $T$};
	\node (i)[intercept] at (0,3.5) {};
	\node [left=0.5pt of i] {  $I_i^k$};
	\node (i1)[intercept] at (0.435,3.611) {};
	\draw[thin,black] (i1) to (t);
	
	\draw[dashed,blue!50,->] (ps) to (i);
	\draw[dashed,blue!50,->] (e1) to (i);
	
	\node at (1.4,4.6) {  $I_i^{k+1}(\theta)$};
	\draw[black!75,->] (1.05,4.35) to (0.5,3.7);
	\node at (2.35,3.9) {  $V_i^{k+1}(\theta)$};
	\draw[black!75,->] (1.55,3.8) to (0.75,3.57);
	\draw[<->,black!75] (0,2.9) to (1,2.9);
	\node at (0.5,2.6) {  $V_i^k$};
	
\end{tikzpicture}}
		\caption{One sampling interval later}
		\label{fig:sd_step}
	\end{subfigure}
	\caption{Sampled-data interaction between $P$ and $E_i$}
	\label{fig:sampled_data}
\end{figure}


For each active evader $E_i\in A^k$, let $L_i^k$ be the perpendicular bisector
of the segment joining $\x_P^k$ and $\x_i^k$, let $I_i^k$ be the corresponding
\texttt{1v1} interception point, and let
$\theta_i^{\star,k},\psi_i^{\star,k}$ be the local \texttt{1v1} optimal pursuer
and evader headings. The above terms are sampled quantities of the standard \texttt{1v1} TGG and are illustrated in detail in Figure \ref{fig:sd_state}. {Accordingly, $V_i^k$ denotes the capture margin \eqref{eq:value_def} evaluated at the sampled state $\X^k$, i.e.,}
\begin{equation}
	V_i^k:=\frac{\|\x_i^k-\x_T\|^2-\|\x_P^k-\x_T\|^2}{2\|\x_P^k-\x_i^k\|}.
	\label{eq:margin}
\end{equation}
{In particular, $V_i^k\ge0$ if and only if $\|\x_T-\x_P^k\|\le\|\x_T-\x_i^k\|$, i.e., the target lies outside $\mR_i(\X^k)$.} Consequently, the target lies in $\mR_P(\X^k)$ if and only if $V_i^k\ge0$ for every $i\in A^k$. We also define the distances
\begin{align}
	R_i^k&:=\|\x_P^k-I_i^k\|=\|\x_i^k-I_i^k\|,\\
	K_i^k&:=\tfrac12\|\x_P^k-\x_i^k\|.
\end{align}
Each evader applies its sampled local \texttt{1v1} optimal heading $\psi_i^{\star,k}$, so its one-step position is given by 
\begin{align}
	\x_i^{k+1}=\x_i^k+\Delta t e(\psi_i^{\star,k}),
	\qquad i\in A^k.
\end{align}
Similarly, if the pursuer uses a heading $\theta\in\mathbb S^1$ over the same
interval, its one-step position is
\begin{align}
	\x_P^{k+1}(\theta)=\x_P^k+\Delta te(\theta).
\end{align}
We denote the corresponding one-step game state at $t_{k+1}$ by
$\X^{k+1}(\theta)$. The effect of the pursuer's heading $\theta$ on the capture margin after one time step is denoted by $V_i^{k+1}(\theta)$. This one-step capture margin is evaluated at the one-step positions $\x_P^{k+1}(\theta)$ and $\x_i^{k+1}$, and is given by
\begin{align}
	V_i^{k+1}(\theta)=
	\frac{\|\x_i^{k+1}-\x_T\|^2-\|\x_P^{k+1}(\theta)-\x_T\|^2}
	{2\|\x_P^{k+1}(\theta)-\x_i^{k+1}\|}.
	\label{eq:one-step-margin}
\end{align}
{It is worth noting that $V_i^{k+1}$ coincides with the function $U_i$ introduced in Definition \ref{def:notations} when $\delta t=\Delta t$. The one-step quantities are illustrated in Figure \ref{fig:sd_step}.} Furthermore, if Assumption \ref{assumption:pi_maxrange} holds at $\X^k$, following Theorem \ref{theorem:ne}, the Pareto-optimal set for the instantaneous local decision problem at $(t_k,\X^k)$ is the interval
\begin{align}
	\Theta^k&:=[\theta_{m^k}^{\star,k},\theta_{M^k}^{\star,k}],\\
	m^k&\in\argmin_{i\in A^k}\theta_i^{\star,k},\quad
	M^k\in\argmax_{i\in A^k}\theta_i^{\star,k}.
\end{align}
Hence, any $\theta\in\Theta^k$ is an instantaneous Pareto-optimal heading for
the pursuer at $t_k$. 


To select a particular pursuer heading from $\Theta^k$, we now define the sampled-data strategy. For each active evader $E_i$, $i\in A^k$, we compute its one-step position $\x_i^{k+1}$ under $\psi_i^{\star,k}$ and select the critical evader at $t_k$ as
\begin{align} \label{eq:critical_evader}
	i^k\in\argmin_{i\in A^k}\|\x_i^{k+1}-\x_T\|.
\end{align}
Thus, the critical evader is the one closest to the target at the next sampling instant, with its one-step position providing a measure of urgency relevant to the safety requirement at $t_{k+1}$. The pursuer then applies its corresponding \texttt{1v1} optimal heading against this critical evader at $t_k$, given by
\begin{align}
	\bar\theta^k:=\theta_{i^k}^{\star,k}. \label{eq:SD_controller}
\end{align}
If the minimizer is not unique, any one of the minimizers may be chosen. {By Corollary~\ref{cor:single_pareto}, $\bar\theta^k$ is Pareto-optimal at every sampling instant, so committing to the critical evader incurs no loss of Pareto optimality; whenever Assumption~\ref{assumption:pi_maxrange} holds at $\X^k$, it moreover lies in $\Theta^k$.} Under the pursuer strategy \eqref{eq:SD_controller}, we establish the guarantees (P1) and (P2) in the following two subsections. 

\subsection{Safety Guarantee}
\label{subsec:safety}

In this subsection, we show that the target's safety is guaranteed (P1) as long as the game starts with the target in the pursuer dominance region, and the pursuer follows the strategy \eqref{eq:SD_controller}. To this end, we first show that the target is not invaded as long as it lies within $\mR_P$.

\begin{lemma}
	\label{lemma:RP_safety}
	Let $\rho>2\r$. {No active evader invades the target at $t_k$} if $\x_T\in\mR_P(\X^k)$.
\end{lemma}
\begin{proof}
	Suppose for contradiction an evader $E_i$ with $i\in A^k$ {is declared to have invaded the target at} $t_k$, then we have 
	\begin{equation}
		\|\x_i^k-\x_T\|\le\r, \label{eq:te_capture} \text{ and }	 \|\x_P^k-\x_i^k\|>\rho. 
	\end{equation}
	Since $\x_T\in\mR_P(\X^k)$, we have $\|\x_P^k-\x_T\|\le\|\x_i^k-\x_T\|$. Using the first equation of \eqref{eq:te_capture} this results in 
	\begin{equation}
		\|\x_P^k-\x_T\|\le\r. \label{eq:pt_dist}
	\end{equation}
	Finally, using the second equation \eqref{eq:te_capture} and the triangle inequality, 
	\begin{equation*}
		\begin{aligned}
			\rho<\|\x_P^k-\x_i^k\|\le\|\x_i^k-\x_T\|+\|\x_P^k-\x_T\|\leq2\r
		\end{aligned}
	\end{equation*}
	which is a contradiction to $\rho>2\r$, thus proving the lemma. 
\end{proof}
Next, we define a heading that remains one-step safe. 

\begin{definition}
	A pursuer heading $\theta\in\mathbb S^1$ at $t_k$ is referred to as one-step safe whenever
	$\x_T\in \mathcal R_P(\X^k)$ implies
	$\x_T\in \mathcal R_P(\X^{k+1}(\theta))$.
\end{definition}
Here, $\mR_P(\X^{k+1}(\theta))$ is evaluated over the active set $A^{k+1}$. Hence, evaders captured at $t_{k+1}$ no longer constrain the pursuer dominance region, and one-step safety only requires the target to remain in the pursuer dominance region with respect to the evaders that are still active.
\begin{lemma}[Interception invariance]\label{lem:inv}
	Let $\rho > 2\Delta t$ and $\x_T\in \mathcal R_P(\X^k)$. If over
	$[t_k,t_{k+1})$ the pursuer applies $\theta_i^{\star,k}$ and the corresponding active
	evader $E_i$ applies $\psi_i^{\star,k}$, then
	\[
	L_i^{k+1}=L_i^k,\qquad
	I_i^{k+1}=I_i^k,\qquad
	V_i^{k+1}(\theta_i^{\star,k})=V_i^k.
	\]
\end{lemma}

\begin{proof}
	For an active evader $E_i$, we have $\|\x_i^k-\x_P^k\|>\rho$. Since $I_i^k\in
	L_i^k$, it follows that
	\begin{equation}
		R_i^k\ \ge\ \tfrac12\|\x_i^k-\x_P^k\|\ >\ \tfrac{\rho}{2}\ > \Delta t.
		\label{eq:noovershoot}
	\end{equation}
	Since both players move with unit speed toward the common point $I_i^k$ and
	each starts at distance $R_i^k>\Delta t$, neither reaches or crosses $I_i^k$
	during $[t_k,t_{k+1})$. Since $\x_P^k$ and $\x_i^k$ are reflections across
	$L_i^k$, and their headings toward $I_i^k$ (which lies on $L_i^k$) are likewise reflections across $L_i^k$, the updated positions remain reflections across $L_i^k$. Hence $L_i^{k+1}=L_i^k$ and $I_i^{k+1}=I_i^k$. Since neither player crosses $L_i^k$, the pursuer side of the bisector is preserved, and thus
	$V_i^{k+1}(\theta_i^{\star,k})=V_i^k$.
\end{proof}
The next theorem {shows} that {the strategy \eqref{eq:SD_controller}} ensures safety of the target.
\begin{theorem}\label{thm:safety}
	Let $\rho>2\Delta t$ and assume that $\x_T\in \mathcal R_P(\X^0)$. Then
	the strategy
	\eqref{eq:SD_controller} is one-step safe\chg{,} ensuring that $\x_T\in\mR_P(\X^k),~\forall {k\ge0}$. Thus, no active evader reaches the target before capture. {Moreover, the selected heading is Pareto-optimal at every $t_k$.}
\end{theorem}
\begin{proof}
	{By Corollary~\ref{cor:single_pareto}, the implemented heading is Pareto-optimal at every $t_k$.} To show that this heading is one-step safe, assume
	$\x_T\in \mathcal R_P(\X^k)$ at $t_k$, which implies
	$V_i^k\ge0$ for all $i\in A^k$. From Lemma \ref{lem:inv} we have
	\begin{align*}
		V_{i^k}^{k+1}(\bar\theta^k)=V_{i^k}^k\ge0,
	\end{align*}
	and from \eqref{eq:one-step-margin} this is equivalent to  
	\begin{align*}
		\|\x_P^{k+1}-\x_T\|\le \|\x_{i^k}^{k+1}-\x_T\|.
	\end{align*} 
	By the choice of $i^k$ in \eqref{eq:critical_evader},
	\begin{align*}
		\|\x_{i^k}^{k+1}-\x_T\|\le\|\x_i^{k+1}-\x_T\|,
		\quad \forall i\in A^k.
	\end{align*}
	Hence
	\begin{align*}
		\|\x_P^{k+1}-\x_T\|\le\|\x_i^{k+1}-\x_T\|,
		\quad \forall i\in A^k,
	\end{align*}
	so $V_i^{k+1}(\bar\theta^k)\ge0$ for all $i\in A^k$, implying that
	$\x_T\in \mathcal R_P(\X^{k+1})$. {Hence,} the heading chosen by the	strategy \eqref{eq:SD_controller} is one-step safe. {Moreover, since} $\x_T\in\mR_P(\X^k)$ for all $k$, Lemma~\ref{lemma:RP_safety} ensures that no active evader is declared to have invaded the target at any sampling instant.
	
	Next, to prove that the target remains safe, it {is left} to exclude active evaders reaching the target between sampling instants. Fix $k$ and $i\in A^k$. Over 
	$[t_k,t_{k+1})$, evader $E_i$ moves at most distance $\Delta t$ toward $I_i^k$.
	Since  $\rho> 2\Delta t$ we have that $R_i^k>\Delta t$ (see \eqref{eq:noovershoot}), it therefore remains strictly on its side of $L_i^k$,
	while $V_i^k>0$ places the target strictly on the opposite side. Hence,
	throughout $[t_k,t_{k+1})$ the evader never reaches the target. Since these intervals cover
	$[0,\infty)$, no evader reaches the target before capture.
\end{proof}
\subsection{Finite-Time Capture Guarantee}
\label{subsec:ftcapture}
The safety result above guarantees that the target is never breached, but it
does not by itself imply that all evaders are captured in finite time. In this subsection
we show that the strategy \eqref{eq:SD_controller} also ensures that all the evaders are captured in a finite time (P2). To this end, {we first} need the following auxiliary result on strict margin decrease.

\begin{lemma}[Margin decrease]\label{lem:margindecrease}
	Let $\rho>2\Delta t$, let $E_i$ be an active evader at $t_k$, i.e., $i\in A^k$, and let $V_i^k\ge0$. Then, for every heading $\theta\in \mathbb S^1$, 
	\begin{align}
		V_i^k-V_i^{k+1}(\theta)&\ \ge\ c\,\bigl(1-\cos ad(\theta,\theta_i^{\star,k})\bigr)
		\ \ge\ 0,\label{eq:margin_decrease}\\
		c&:=\frac{\Delta t}{2}~\frac{\rho-2\Delta t}{\rho+2\Delta t}>0.\notag 
	\end{align}
	Furthermore, $V_i^{k+1}(\theta)=V_i^k$ if $\theta=\theta_i^{\star,k}$ and $V_i^{k+1}(\theta)<V_i^k$ otherwise. 
\end{lemma}

\begin{proof}
	Using the definition of the signed margin \eqref{eq:one-step-margin} at the next sample, {the one-step} margin difference can be written as
	\begin{equation}
		V_i^k-V_i^{k+1}(\theta)
		=
		\frac{\Psi_i^k(\x_P^{k+1}(\theta))-\|\x_i^{k+1}-\x_T \|^2}
		{2\|\x_P^{k+1}(\theta)-\x_i^{k+1}\|},
		\label{eq:psi}
	\end{equation}
	where 
	\begin{align}
		\Psi_i^k(\x):=\|\x-\x_T\|^2+2V_i^k\|\x-\x_i^{k+1}\|.
		\label{eq:Psifun}
	\end{align}
	As the map $\Psi_i^k:\R^2\rightarrow \mathbb R$ is convex, we have for all $\theta\in \mathbb S^1$
	\begin{align}
		&\Psi_i^k(\x_P^{k+1}(\theta))
		\ge
		\Psi_i^k(\x_P^{k+1}(\theta_i^{\star,k}))\notag \\
		&\quad  +
		{\big(\nabla\Psi_i^k(\x_P^{k+1}(\theta_i^{\star,k}))\big)}^\top
		\bigl(\x_P^{k+1}(\theta)-\x_P^{k+1}(\theta_i^{\star,k})\bigr).
		\label{eq:convexity}
	\end{align}
	When the pursuer applies $\theta_i^{\star,k}$ and evader $E_i$ applies
	$\psi_i^{\star,k}$ over $[t_k,t_{k+1})$, the one-step positions are
	\begin{equation}
		\begin{aligned}
			&\x_P^{k+1}(\theta_i^{\star,k})
			=\x_P^k+\Delta t e(\theta_i^{\star,k}) =
			\x_P^k+\frac{\Delta t}{R_i^k}(I_i^k-\x_P^k),\\
			&\x_i^{k+1} 
			=\x_i^k+\Delta t e(\psi_i^{\star,k}) =
			\x_i^k+\frac{\Delta t}{R_i^k}(I_i^k-\x_i^k).
			\label{eq:convex_lemma_aux}
		\end{aligned}
	\end{equation}
	
	From Lemma~\ref{lem:inv}, $
	V_i^{k+1}(\theta_i^{\star,k})=V_i^k$,
	and therefore
	\begin{align}
		\Psi_i^k(\x_P^{k+1}(\theta_i^{\star,k}))=\|\x_i^{k+1}-\x_T \|^2. \label{eq:psibase}
	\end{align}
	
	Let ${\eta}_i^k$ denote the unit normal to $L_i^k$ pointing toward the pursuer
	side. Since $V_i^k\ge0$, we get
	\begin{align*}
		&\x_T-I_i^k=V_i^k\,{\eta}_i^k,
		\quad
		\x_P^k-\x_i^k=\|\x_P^k-\x_i^k\|\,{\eta}_i^k.\notag \\
		&	\x_P^{k+1}(\theta_i^{\star,k})-\x_i^{k+1}=\left(1-\frac{\Delta t}{R_i^k}\right)\|\x_P^{k} -\x_i^k\|{\eta}_i^k. 
	\end{align*}
	Using the above we obtain
	\begin{align}
		\nabla\Psi_i^k(\x_P^{k+1}(\theta_i^{\star,k}))
		&=
		2(\x_P^{k+1}(\theta_i^{\star,k})-\x_T)
		+
		2V_i^k
		\,{\eta}_i^k\notag \\
		&=
		2(\x_P^{k+1}(\theta_i^{\star,k})-I_i^k)\notag \\
		&=2\left(1-\frac{\Delta t}{R_i^k}\right)(\x_P^{k} -I_i^k).\label{eq:psigrad}
	\end{align}
	{Substituting \eqref{eq:psibase} and \eqref{eq:psigrad} into \eqref{eq:convexity}, and the result into \eqref{eq:psi}, gives}
	\begin{align}
		&		V_i^k-V_i^{k+1}(\theta)   \notag\\
		&\geq 	\frac{
			\left(1-\frac{\Delta t}{R_i^k}\right)(\x_P^{k} -I_i^k)^\top
			\bigl(\x_P^{k+1}(\theta)-\x_P^{k+1}(\theta_i^{\star,k})\bigr)}
		{\|\x_P^{k+1}(\theta)-\x_i^{k+1}\|}.\label{eq:margindiffred}
	\end{align}
	Using \eqref{eq:convex_lemma_aux}, we have that $\x_P^{k+1}(\theta)-\x_P^{k+1}(\theta_i^{\star,k})=\Delta t(e(\theta)-e(\theta_i^{\star,k}))$. {This displacement is shown by the thick black segment} joining $P^{k+1}(\theta_i^{\star,k})$ and $P^{k+1}(\theta)$ in Figure \ref{fig:sd_step}. We also know that $I_i^k-\x_P^k=R_i^ke(\theta_i^{\star,k})$. Then, the numerator of \eqref{eq:margindiffred} is written as
	\begin{align*}
		&\left(1-\frac{\Delta t}{R_i^k}\right)(\x_P^{k} -I_i^k)^\top
		\bigl(\x_P^{k+1}(\theta)-\x_P^{k+1}(\theta_i^{\star,k})\bigr)\\
		& = -\Delta t\left(1-\frac{\Delta t}{R_i^k}\right)R_i^ke(\theta_i^{\star,k})^\top \left(e(\theta)-e(\theta_i^{\star,k})\right)\\
		&=-\Delta t ~R_i^k\left(1-\frac{\Delta t}{R_i^k}\right) \left( \cos(ad(\theta,\theta_i^{\star,k}))-1\right).
	\end{align*}
	Next, the denominator in \eqref{eq:margindiffred} satisfies 
	\begin{align*}
		\|\x_P^{k+1}(\theta)-\x_i^{k+1}\|
		&	\le
		\|\x_P^k-\x_i^k\|+2\Delta t\notag\\
		&	=2K_i^k+2\Delta t
		\le
		2R_i^k+2\Delta t.
	\end{align*}
	Using the previous two calculations we get
	\begin{align*}
		V_i^k-V_i^{k+1}(\theta)
		&\ge
		\frac{(R_i^k-\Delta t)\Delta t}{2R_i^k+2\Delta t}~
		\bigl(1-\cos(ad(\theta,\theta_i^{\star,k}))\bigr)\\
		&=
		\frac{\Delta t}{2}~\frac{R_i^k-\Delta t}{R_i^k+\Delta t}~
		\bigl(1-\cos(ad(\theta,\theta_i^{\star,k}))\bigr).
	\end{align*}
	As the evader $i$ is active we have $\|{\x_P^k}-\x_i^k\|=2K_i^k>\rho$
	which implies $2R_i^k\geq 2K_i^k>\rho$. Further as the map 
	$z\mapsto \frac{z-\Delta t}{z+\Delta t}$ is increasing we have
	\begin{align*}
		\frac{R_i^k-\Delta t}{R_i^k+\Delta t}
		>
		\frac{\rho/2-\Delta t}{\rho/2+\Delta t}
		=
		\frac{\rho-2\Delta t}{\rho+2\Delta t},
	\end{align*}
	which gives the stated bound.  
\end{proof}
The main result on {finite-time} capture is stated below.
\begin{theorem} \label{thm:ftcapture}
	Let $\rho>2\Delta t$ and assume that $\x_T\in \mathcal R_P(\X^0)$. Then the strategy \eqref{eq:SD_controller} ensures the capture of every evader in finitely many time-steps.
\end{theorem}
\begin{proof}
	As shown by Theorem \ref{thm:safety}, following the strategy \eqref{eq:SD_controller}, $\x_T\in\mR_P(\X^k)$ and consequently $V_j^k\ge0$ for every $k$ and every $j\in A^k$. Denote $\eta_j^k$ as the unit normal to $L_j^k$ pointing towards the pursuer. Let $\alpha_j^k:=ad(\bar\theta^k,\theta_j^{\star,k})$. This angle is illustrated in Figure \ref{fig:sd_step}.
	
	\textbf{Step 1:}  Fix some $k\ge0$ and $j\in A^k$. Denote $u_j^k:=\frac{\x_j^k-I_j^k}{R_j^k}$. Then, we have $\x_j^k=I_j^k+R_j^ku_j^k$. Since $E_j$ is active, \eqref{eq:noovershoot} gives $R_j^k>\rho/2>\Delta t$, so $E_j$ does not reach $I_j^k$ during $[t_k,t_{k+1})$. Hence, moving a distance $\Delta t$ from $\x_j^k$ toward $I_j^k$, it satisfies $\x_j^{k+1}=I_j^k+(R_j^k-\Delta t)u_j^k$ with $R_j^k-\Delta t\in(0,R_j^k)$.
	
	Now, consider a function $g(s):=\|I_j^k+su_j^k-\x_T\|^2$ for $s\in[0,R_j^k]$. Its derivative is given by
	$$
	g'(s)=2(I_j^k-\x_T)^\top u_j^k+2s=\frac{2V_j^kK_j^k}{R_j^k}+2s\ge0,
	$$
	since $I_j^k$ lies on $L_j^k$, giving $(\x_j^k-I_j^k)^\top \eta_j^k=-K_j^k$ and $I_j^k-\x_T=-V_j^k\eta_j^k$. Note that the derivative $g'$ is strictly positive if $s>0$. Using $R_j^k>\Delta t$, we then have $g(R_j^k-\Delta t)<g(R_j^k)$, which implies $\|\x_j^{k+1}-\x_T\|<\|\x_j^k-\x_T\|$. If $B:=\max_{i\in[n]}\|\x_i^0-\x_T\|$, then every active evader satisfies $\|\x_j^k-\x_T\|\le B$. Since $\x_T\in\mR_P(\X^k)$, the pursuer also satisfies $\|\x_P^k-\x_T\|\le B$, as long as there is an active evader. 
	
	\textbf{Step 2:} For any two distinct points $\mathbf p,\mathbf q\in\R^2$, let $I(\mathbf p,\mathbf q)$ be the orthogonal projection of $\x_T$ onto the perpendicular bisector of the line segment joining $\mathbf p$ and $\mathbf q$. 
	
	Denote $R(\mathbf p,\mathbf q):=\|\mathbf p-I(\mathbf p,\mathbf q)\|\ge\tfrac{1}{2}\|\mathbf p-\mathbf q\|$. Note that the dependence of $R$ over $\mathbf p$ and $\mathbf q$ is smooth for $\mathbf p\neq\mathbf q$, making $R$ a continuously differentiable map. Furthermore, $R_j^k=R(\x_P^k,\x_j^k)$. Define the set 
	\begin{align*}
		\Omega:=&\{(\mathbf p,\mathbf q)~\big|~\|\mathbf p-\x_T\|\le B+\Delta t,\\
		&\|\mathbf q-\x_T\|\le B, \|\mathbf p-\mathbf q\|\ge\rho-2\Delta t\}.
	\end{align*}
	The set $\Omega$ is closed and bounded, and hence compact in $\R^4$. Then, for any $(\mathbf p, \mathbf q)\in\Omega$, we have $R(\mathbf p,\mathbf q)\ge(\rho-2\Delta t)/2>0$. Let $C:=\max_\Omega\|\nabla_\mathbf pR\|<\infty$. 
	
	\textbf{Step 3:} Fix some $k$ and $j\in A^k$. Recall that $\x_P^{k+1}(\theta_j^{\star,k})=\x_P^k+\Delta t e(\theta_j^{\star,k})$. By the argument used in the proof of Lemma \ref{lem:inv}, $\x_P^{k+1}(\theta_j^{\star,k})$ and $\x_j^{k+1}$ are reflections about $L_j^k$. Furthermore, both these points are a distance $R_j^k-\Delta t$ away from $I_j^k$; as illustrated in Figure \ref{fig:sd_step}. Hence, $R(\x_P^{k+1}(\theta_j^{\star,k}),\x_j^{k+1})=R_j^k-\Delta t$. The actual position satisfies $\x_P^{k+1}-\x_P^{k+1}(\theta_j^{\star,k})=\Delta t\bigl(e(\bar\theta^k)-e(\theta_j^{\star,k})\bigr)$, and since $\|e(a)-e(b)\|^2=2-2\cos(a-b)$ for all $a,b\in\mathbb S^1$, it follows that $\|\x_P^{k+1}-\x_P^{k+1}(\theta_j^{\star,k})\|=\Delta t\sqrt{2-2\cos\alpha_j^k}=2\Delta t\sin(\alpha_j^k/2)$. This distance is the length of the chord joining $P^{k+1}(\theta)$ and $P^{k+1}(\theta_j^{\star,k})$ in Figure \ref{fig:sd_step}.
	
	Every point $\mathbf z$ on the segment joining $\x_P^{k+1}(\theta_j^{\star,k})$ and $\x_P^{k+1}$ lies within a $\Delta t$ distance from $\x_P^k$, hence $\|\mathbf z-\x_T\|\le B+\Delta t$ using triangle inequality through $\x_P^k$ and the result established in {Step 1}. Again using triangle inequality, we have $\|\x_P^k-\x_j^k\|\le\|\x_P^k-\mathbf z\|+\|\mathbf z-\x_j^{k+1}\|+\|\x_j^{k+1}-\x_j^k\|$ which results in $\|\mathbf z-\x_j^{k+1}\|\ge\|\x_P^k-\x_j^k\|-2\Delta t>\rho-2\Delta t$. Finally, using $\|\x_j^{k+1}-\x_T\|\le B$ from Step 1, we get $(\mathbf z,\x_j^{k+1})\in\Omega$. Applying the mean value theorem to $R(.,\x_j^{k+1})$ along the segment from $\x_P^{k+1}(\theta_j^{\star,k})$ to $\x_P^{k+1}$, we get 
	\begin{equation}
		\begin{aligned}
			R(\x_P^{k+1},\x_j^{k+1})&\le R(\x_P^{k+1}(\theta_j^{\star,k}),\x_j^{k+1})\\
			&\qquad+C\|\x_P^{k+1}-\x_P^{k+1}(\theta_j^{\star,k})\|\\
			\implies R_j^{k+1}&\le R_j^k-\Delta t+2C\Delta t\sin\bigl(\alpha_j^k/2\bigr).
		\end{aligned}
		\label{eq:R_decrease}
	\end{equation}
	
	\textbf{Step 4:} Suppose for contradiction, that not every evader is captured in finitely many time-steps. Since $A^{k+1}\subseteq A^k$, there exists $k_1$ such that $A^k=A^{k_1}\neq\emptyset$ for all $k\ge k_1$. Fix some $j\in A^{k_1}$. For every $K\ge k_1$, using $V_j^{K+1}\ge0$ and Lemma \ref{lem:margindecrease}, we get 
	$$
	c\sum\limits_{k=k_1}^K(1-\cos\alpha_j^k)\le V_j^{k_1}-V_j^{K+1}\le V_j^{k_1}. 
	$$
	Since the terms of the series $\sum_{k=k_1}^\infty(1-\cos\alpha_j^k)$ are non-negative and the partial sums are bounded, {the series converges, and hence} $\alpha_j^k\to0$. Choose $k_2\ge k_1$ such that $2C\sin(\alpha_j^k/2)\le\tfrac12$ for all $k\ge k_2$. Then \eqref{eq:R_decrease} gives $R_j^{k+1}\le R_j^k-\Delta t/2$ for all $k\ge k_2$. Since $R_j^k$ decreases at least $\Delta t/2$ every time-step for all $k\ge k_2$, $\exists k$ such that $R_j^k\le\rho/2$. However, $E_j$ is active, so $R_j^k\ge\tfrac12\|\x_P^k-\x_j^k\|>\rho/2$, which is a contradiction. Hence every evader is captured in finitely many time-steps.
\end{proof}


\subsection{Robust Control Design for Evader Strategy Deviations}
\label{subsec:robust}
{The guarantees of Theorems~\ref{thm:safety} and~\ref{thm:ftcapture} rely on Assumption~\ref{assumption}, i.e., on each evader following $\psis{i}$. In practice, an evader may deviate from this strategy, and finite-time capture can then no longer be guaranteed: an evader that moves directly away from the pursuer avoids capture indefinitely, since the agents have equal speeds. In this subsection, we therefore relax Assumption~\ref{assumption} and augment strategy \eqref{eq:SD_controller} so that the safety of the target is still guaranteed.}


{We introduce the augmented strategy} to guarantee robustness against evader deviations as follows:
\begin{equation}
	\bar\theta^k = \begin{cases}
		\theta_{i^k}^{\star,k}, & \x_T\in \mathcal R_P(\X^k),\\[4pt]
		\operatorname{atan2}\bigl(y_T-y_P^k,\;x_T-x_P^k\bigr), & \text{otherwise,}
	\end{cases}
	\label{eq:SD_controller_robust}
\end{equation}
where $\operatorname{atan2}(y,x)$ denotes the four-quadrant inverse tangent, i.e., the angle of the vector $(x,y)$ taken modulo $2\pi$. The above strategy \eqref{eq:SD_controller_robust} {directs} the pursuer to apply the strategy \eqref{eq:SD_controller} whenever the target is currently safe, and head directly toward the target whenever it is not. No commitment to a particular evader is required once the fallback triggers: the pursuer reverts to \eqref{eq:SD_controller} as soon as $\x_T\in\mathcal R_P(\X^k)$ is restored. 
\begin{lemma}	\label{lemma:safety_invariant}
	Let $\x_T\in\mR_P(\X^0)$, and let the pursuer follow the controller \eqref{eq:SD_controller_robust}. Then, independent of the evader headings, we have
	\begin{equation}
		\|\x_i^k-\x_T\|\ge\|\x_P^k-\x_T\|-2\Delta t		\label{eq:safety_invariant}
	\end{equation}
	for every $k\in\mathbb N$ and $i\in A^k$. 
\end{lemma}
\begin{proof}
	Since, each active evader $i\in A^k$ travels at most $\Delta t$ over the sampling interval $[t_k,t_{k+1})$, we get $\|\x_i^{k+1}-\x_T\|\ge\|\x_i^k-\x_T\|-\Delta t$ using triangle inequality. Similarly, $\|\x_P^{k+1}-\x_T\|\le\|\x_P^k-\x_T\|+\Delta t$ for any pursuer heading.
	
	We prove the Lemma using induction on $k$. Since $\x_T\in\mR_P(\X^0)$, we have $\|\x_P^0-\x_T\|\le\|\x_i^0-\x_T\|$ for all $i\in A^0$, which proves the base case of $k=0$. Assume \eqref{eq:safety_invariant} holds true for some $k\in\mathbb N$, and let $i\in A^{k+1}\subseteq A^k$.
	
	If $\x_T\in\mR_P(\X^k)$, then $\|\x_i^k-\x_T\|\ge\|\x_P^k-\x_T\|$. Since $\|\x_P^{k+1}-\x_T\|\le\|\x_P^k-\x_T\|+\Delta t$ for any pursuer heading, we have
	\begin{equation*}
		\begin{aligned}
			\|\x_i^{k+1}-\x_T\|&\ge\|\x_i^k-\x_T\|-\Delta t\ge\|\x_P^k-\x_T\|-\Delta t\\
			&\ge\|\x_P^{k+1}-\x_T\|-2\Delta t.
		\end{aligned}
	\end{equation*}
	In the case that $\x_T\notin\mR_P(\X^k)$, the pursuer heads toward the target. If $\|\x_P^k-\x_T\|\ge\Delta t$, then $\|\x_P^{k+1}-\x_T\|=\|\x_P^{k}-\x_T\|-\Delta t$, and by the induction hypothesis \eqref{eq:safety_invariant}, 
	\begin{equation*}
		\begin{aligned}
			\|\x_i^{k+1}-\x_T\|&\ge\|\x_i^k-\x_T\|-\Delta t\ge\|\x_P^k-\x_T\|-3\Delta t\\
			&\ge\|\x_P^{k+1}-\x_T\|-2\Delta t.
		\end{aligned}
	\end{equation*}
	If $\|\x_P^k-\x_T\|<\Delta t$, then $\|\x_P^{k+1}-\x_T\|\le\Delta t$, so $\|\x_P^{k+1}-\x_T\|-2\Delta t\le0\le\|\x_i^{k+1}-\x_T\|$. Hence \eqref{eq:safety_invariant} holds for all $k$ by induction. 
\end{proof}
\begin{theorem}
	\label{theorem:finite_safety}
	Let $\rho\ge4\Delta t$ and $\x_T\in\mR_P(\X^0)$, and let the pursuer follow \eqref{eq:SD_controller_robust}. Then, for arbitrary evader headings, no invasion of the target is declared at any sampling instant, i.e., $\|\x_i^k-\x_T\|>\Delta t$ for all $k\in\mathbb N$ and $i\in A^k$.
\end{theorem}
\begin{proof}
	Suppose that $\|\x_i^k-\x_T\|\le\Delta t$ for some $k\in\mathbb N$ and $i\in A^k$. By Lemma~\ref{lemma:safety_invariant}, $\|\x_P^k-\x_T\|\le\|\x_i^k-\x_T\|+2\Delta t\le3\Delta t$, and therefore
	\[
	\|\x_P^k-\x_i^k\|\le\|\x_P^k-\x_T\|+\|\x_i^k-\x_T\|\le4\Delta t\le\rho.
	\]
	Thus $E_i$ satisfies the capture condition at $t_k$, contradicting $i\in A^k$.
\end{proof}

\par
\begin{remark}
	{The robust strategy \eqref{eq:SD_controller_robust} ensures target safety regardless of the evaders' headings; in particular, it does not require the evaders to follow their perceived \texttt{1v1} optimal strategies or to act in an uncoordinated manner. However, this robustness comes at the cost of a more stringent requirement on the pursuer's capture radius: $\rho\ge4\Delta t$, compared with $\rho>2\Delta t$ in Theorems~\ref{thm:safety} and~\ref{thm:ftcapture}.}

	{In the proof of Theorem~\ref{theorem:finite_safety}, the heading applied when $\x_T\in\mR_P(\X^k)$ enters only through the bound $\|\x_P^{k+1}-\x_T\|\le\|\x_P^k-\x_T\|+\Delta t$, which holds for any heading owing to the unit speed of the pursuer. Consequently, safety is preserved irrespective of this heading, including any heading in the Pareto-optimal set $\Theta^k$. Thus, the target's membership in the pursuer's dominance region determines the role of the selected heading: when $\x_T\notin\mR_P(\X^k)$, heading towards the target ensures its safety, whereas when $\x_T\in\mR_P(\X^k)$, the selected heading governs the capture of the evaders. Unlike the trivial strategy of moving towards the target and remaining there, which guarantees safety but never captures any evader, \eqref{eq:SD_controller_robust} heads towards the target only when $\x_T\notin\mR_P(\X^k)$.}
\end{remark}

\section{Experimental Studies and Numerical Simulations}
\label{sec:experimental}
In this section, we validate the proposed sampled-data control framework through multi-robot experiments and numerical simulations. The experimental studies demonstrate the real-time implementation of the proposed strategy \eqref{eq:SD_controller} on a robotic testbed for a \texttt{1v2} aTGG. The simulations complement the experimental results by examining scenarios beyond the experimental setup, including games with more than two evaders, deviations from the evaders’ assumed optimal strategies, and dynamic changes in the capture sequence.
\subsection{Experimental Studies}
\label{subsec:experiments}
\begin{figure}
	\centering
	\includegraphics[scale=0.8]{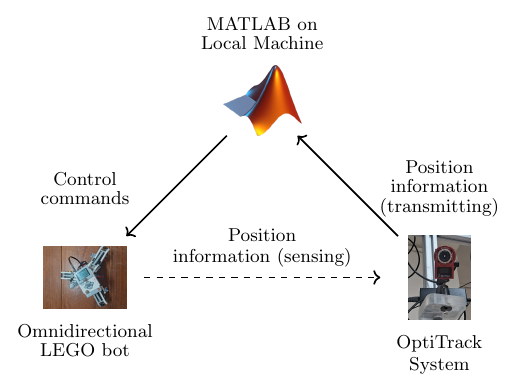}
	\caption{Experimental {setup} for the \texttt{1vn} {aTGG}}
	\label{fig:exp_setup}
\end{figure}
The experimental results illustrate the pursuer’s ability to intercept multiple evaders, consistent with Theorems~\ref{thm:safety} and~\ref{thm:ftcapture}.

The omnidirectional agents are implemented using the LEGO Mindstorms EV3 platform \cite{aswin2014legoHolonomic}. Each LEGO robot has a radius of approximately $0.15\mathrm m$ and approximates the point-mass dynamics in \eqref{eq:dynamics}. The positions of the agents are tracked using the OptiTrack Flex3 motion-capture system \cite{optitrackFlex3}. This positioning information is transmitted to MATLAB on a local computer, which computes the optimal headings for the pursuer and the evaders. These headings in {the world frame} are converted to wheel commands for the LEGO {robots} and communicated via WiFi. An overview of the experimental setup is shown in Figure \ref{fig:exp_setup}. 

{Owing to communication and computation latencies, the time required to complete one control loop, consisting of obtaining the position information, computing the headings, and transmitting the control commands to the LEGO robots, is approximately $\Delta t\approx0.3\,\mathrm{s}$. All agents are commanded to move at a speed of $v=0.18\,\mathrm{m/s}$. Since the dynamics in \eqref{eq:dynamics} assume unit speed, the condition $\rho>2\Delta t$ for target safety and finite-time capture must be adapted to the actual agent speeds: $\Delta t$ is replaced by the distance an agent travels during a single time step, which is nominally $v\Delta t=(0.18\,\mathrm{m/s})(0.3\,\mathrm{s})=0.054\,\mathrm{m}$. Since two robots of radius approximately $0.15\,\mathrm{m}$ come into contact when their centres are $0.3\,\mathrm{m}$ apart, we choose a capture radius of $\rho=0.5\,\mathrm{m}$ to avoid collisions and {hence damage} to the hardware. This choice satisfies $\rho>2v\Delta t$ by a wide margin.} {In addition, the robots exhibit an actuation delay of approximately one control iteration. This delay is not part of the model in \eqref{eq:dynamics}; since it amounts to roughly one additional step of travel, it is accommodated by this margin.}

\begin{figure}[t]
	\centering
	\captionsetup[subfigure]{skip=2pt}
	\begin{subfigure}[t]{0.48\linewidth}
		\centering
		\parbox[c][3.6cm][c]{\linewidth}{\centering
			\includegraphics[width=\linewidth,height=3.6cm,keepaspectratio]{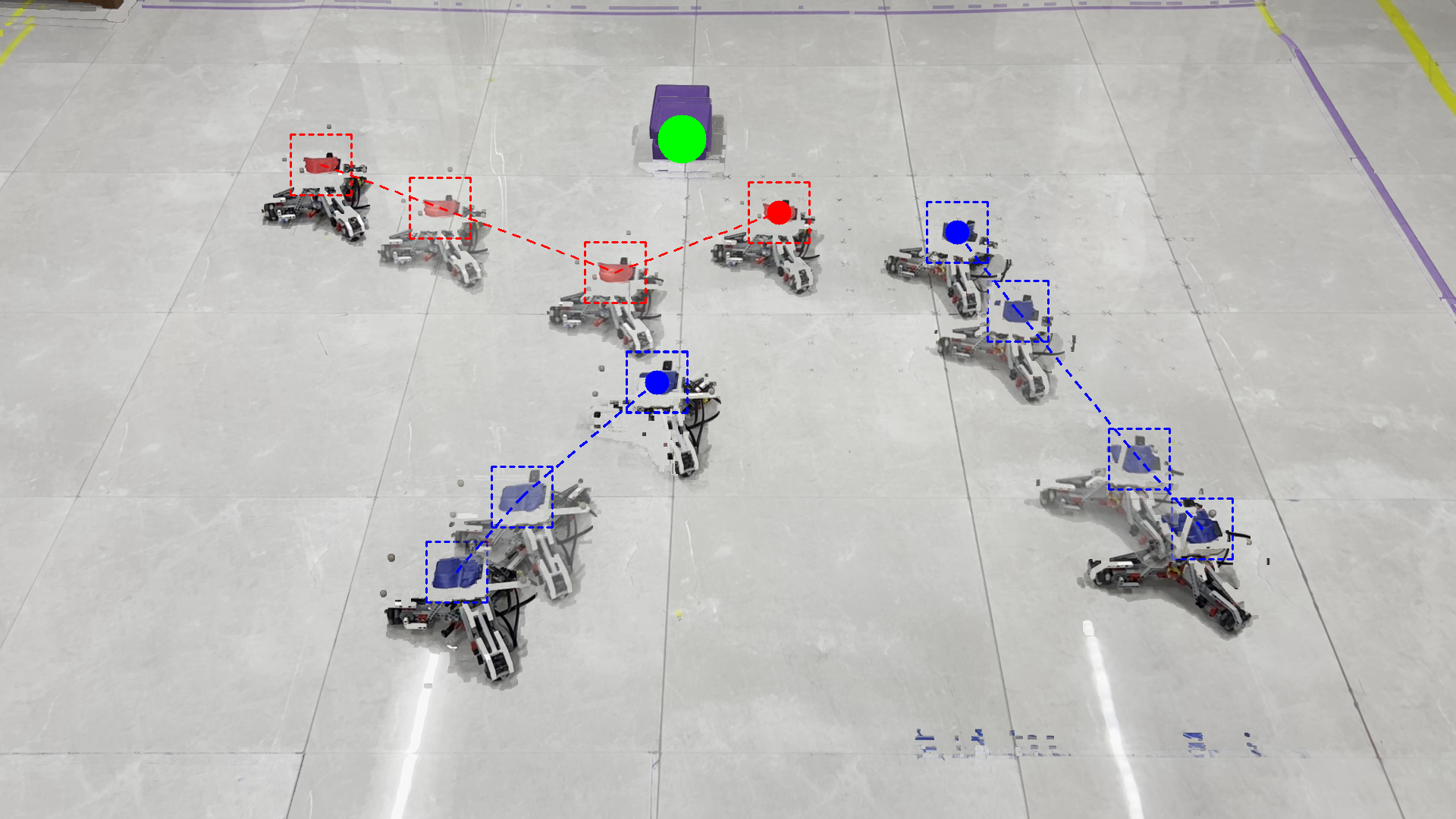}}
		\caption{Experimental scene}
		\label{fig:exp1_new}
	\end{subfigure}\hfill
	\begin{subfigure}[t]{0.48\linewidth}
		\centering
		\parbox[c][3.6cm][c]{\linewidth}{\centering
			\includegraphics[width=\linewidth,height=3.6cm,keepaspectratio]{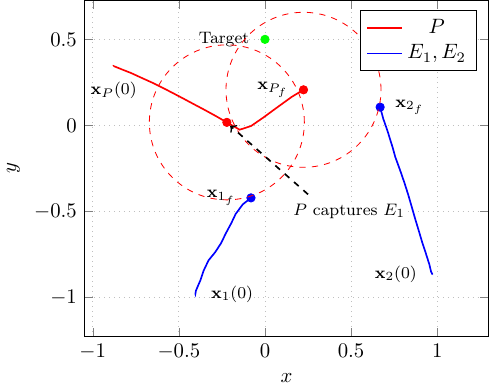}}
		\caption{Agent trajectories}
		\label{fig:exp1_traj}
	\end{subfigure}\\[1mm]
	\begin{subfigure}[t]{0.48\linewidth}
		\centering
		\includegraphics[width=\linewidth]{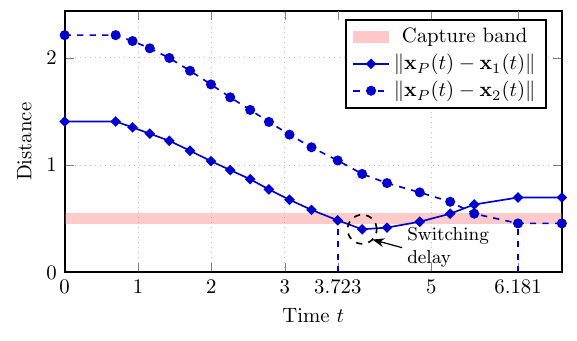}
		\caption{Distance of the pursuer from the evaders}
		\label{fig:exp1_pe}
	\end{subfigure}\hfill
	\begin{subfigure}[t]{0.48\linewidth}
		\centering
		\includegraphics[width=\linewidth]{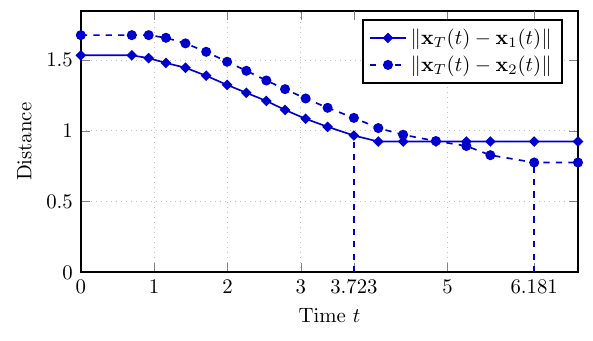}
		\caption{Distance of the target from the evaders}
		\label{fig:exp1_te}
	\end{subfigure}
	\caption{Experimental results for the \texttt{1v2} aTGG of Example~\ref{example:exp1}.}
	\label{fig:exp1}
\end{figure}
\begin{example}
	\label{example:exp1}
	In this example, the target is located at $(0.0\mathrm m,0.5\mathrm m)$, while the pursuer and the two evaders are initially positioned at $(-0.879\mathrm m,0.345\mathrm m)$, $(-0.404\mathrm m,-0.979\mathrm m)$, and $(0.973\mathrm m,-0.864\mathrm m)$, respectively. Each evader $E_i$ moves along the optimal heading direction $\psis{i}$, while the pursuer follows the control law \eqref{eq:SD_controller}. The game starts with the target in the pursuer dominance region. Consequently, both evaders are captured by the pursuer, as guaranteed by Theorem \ref{thm:ftcapture}.
	
	Figure \ref{fig:exp1_new} is a processed image from the experiment video (\url{https://youtu.be/1OgpnvGWlPc}) that highlights the motion of the {robots} throughout the trial, while Figure \ref{fig:exp1_traj} shows the corresponding trajectories of the agents. The red trajectory denotes the pursuer, while the blue trajectories denote the evaders, with the blue dots marking their terminal positions. The red dots on the pursuer trajectory mark the positions at which it captures each evader, each enclosed by a red dashed circle denoting the capture zone. One of these coincides with the pursuer's terminal position, where it captures $E_2$, while the other marks the position at which it captures $E_1$. Notably, after capturing $E_1$, the pursuer continues moving briefly in the same direction before turning to pursue $E_2$. This is due to the actuation delay {noted in the experimental setup}.
	
	Evader $E_1$ is captured at $t=3.723\mathrm s$ at a distance of $0.485\mathrm m$ from the pursuer and $0.967\mathrm m$ from the target, while evader $E_2$ is captured at $t=6.181\mathrm s$ at a distance of $0.456\mathrm m$ from the pursuer and $0.776\mathrm m$ from the target. The reported capture times are the instants at which the capture is registered, i.e., at the end of the control loop in which the capture condition is detected. Figure \ref{fig:exp1_pe} depicts the distance of the evaders from the pursuer, with the red band denoting the capture zone. {$E_1$ enters} its capture zone at $t=3.723\mathrm s$, terminating its pursuit. Owing to the actuation delay noted above, the distance between $E_1$ and the pursuer briefly decreases further in the following time step before increasing as the pursuer turns toward $E_2$. This switching delay is marked by a dashed circle in Figure \ref{fig:exp1_pe}. The distance to $E_2$ decreases steadily until it too enters its capture zone at $t=6.181\mathrm s$, terminating the game. Figure \ref{fig:exp1_te} depicts the distance of the evaders from the target{, showing that both evaders are captured at a considerable distance from the target}. 
\end{example}
\begin{figure}[t]
	\centering
	\captionsetup[subfigure]{skip=2pt}
	\begin{subfigure}[t]{0.48\linewidth}
		\centering
		\parbox[c][3.6cm][c]{\linewidth}{\centering
			\includegraphics[width=\linewidth,height=3.6cm,keepaspectratio]{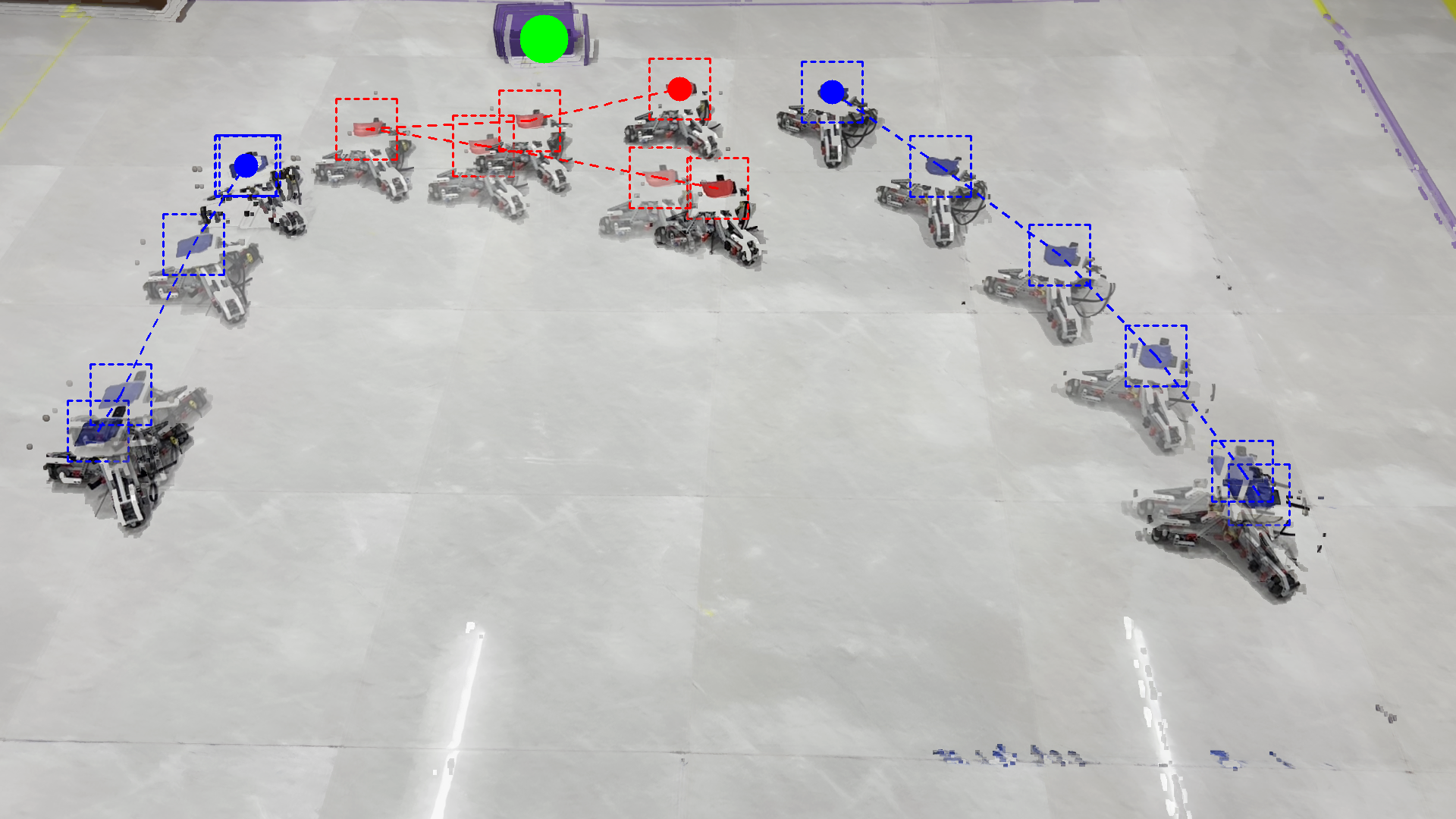}}
		\caption{Experimental scene}
		\label{fig:exp2_new}
	\end{subfigure}\hfill
	\begin{subfigure}[t]{0.48\linewidth}
		\centering
		\parbox[c][3.6cm][c]{\linewidth}{\centering
			\includegraphics[width=\linewidth,height=3.6cm,keepaspectratio]{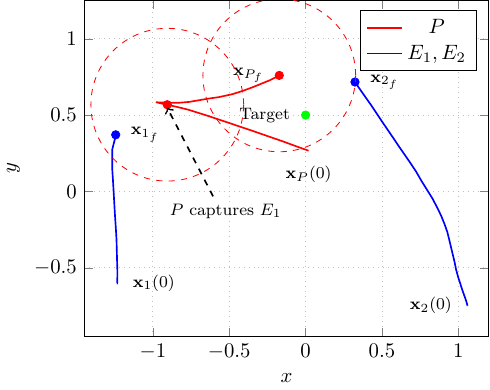}}
		\caption{Agent trajectories}
		\label{fig:exp2_traj}
	\end{subfigure}\\[1mm]
	\begin{subfigure}[t]{0.48\linewidth}
		\centering
		\includegraphics[width=\linewidth]{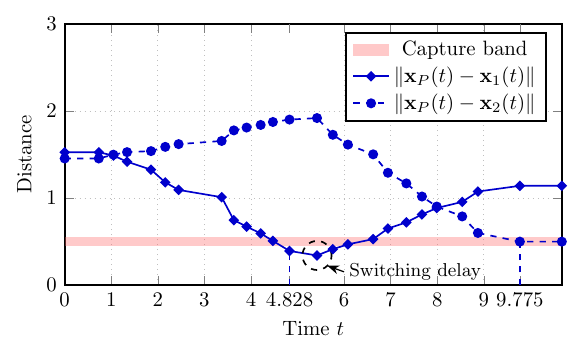}
		\caption{Distance of the pursuer from the evaders}
		\label{fig:exp2_pe}
	\end{subfigure}\hfill
	\begin{subfigure}[t]{0.48\linewidth}
		\centering
		\includegraphics[width=\linewidth]{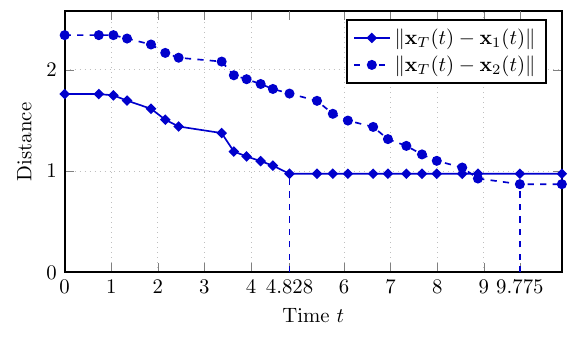}
		\caption{Distance of the target from the evaders}
		\label{fig:exp2_te}
	\end{subfigure}
	\caption{Experimental results for the \texttt{1v2} aTGG of Example~\ref{example:exp2}.}
	\label{fig:exp2}
\end{figure}
\begin{example}
	\label{example:exp2}
	In this example, the target and the pursuer are positioned at $(-0.5\mathrm m,1.0\mathrm m)$ and $(0.02\mathrm m,0.267\mathrm m)$, respectively, while the two evaders are initialized at $(-1.234\mathrm m,-0.601\mathrm m)$ and $(1.06\mathrm m,-0.748\mathrm m)$, respectively. Each evader $E_i$ moves along the optimal heading direction $\psis{i}$, while the pursuer follows the control law \eqref{eq:SD_controller}. The game starts with the target in the pursuer dominance region. Consequently, both evaders are captured by the pursuer, as guaranteed by Theorem \ref{thm:ftcapture}.
	
	Figure \ref{fig:exp2_new} is a processed image from the experiment video (\url{https://youtu.be/XbT5wlr8pvM}) that highlights the motion of the {robots} throughout the trial, while Figure \ref{fig:exp2_traj} shows the corresponding trajectories of the agents, following the same conventions as Figure \ref{fig:exp1_traj} in Example \ref{example:exp1}. As before, the pursuer overshoots briefly after capturing $E_1$ before turning to pursue $E_2$ due to actuation delays. 
	
	Evader $E_1$ is captured first, at $t=4.828\mathrm s$, at a distance of $0.339\mathrm m$ from the pursuer {and} $0.974\mathrm m$ from the target. It is followed by the capture of $E_2$ at $t=9.775\mathrm s$ at a distance of $0.498\mathrm m$ from the pursuer and $0.871\mathrm m$ from the target. Similar to Example \ref{example:exp1}, the capture times are the instants at which the capture is registered. Figure \ref{fig:exp2_pe} depicts the distance of the evaders from the pursuer, with the red band denoting the capture zone. $E_1$ enters its capture zone at $t=4.828\mathrm s$, terminating its pursuit{; as in Example~\ref{example:exp1}, its distance to the pursuer briefly decreases further in the following time step before increasing as the pursuer turns toward $E_2$}. This switching delay is marked by a dashed circle in Figure \chg{\ref{fig:exp2_pe}}. The distance to $E_2$ decreases steadily until it too enters its capture zone at $t=9.775\mathrm s$, terminating the game. Figure \ref{fig:exp2_te} depicts the distance of the evaders from the target. Once either evader is captured, its distance to the target remains constant, and both evaders are captured at a considerable distance from the target.
\end{example}

\subsection{Simulations}

\begin{figure*}[t]
	\centering
	
	\begin{subfigure}[t]{0.32\textwidth}
		\centering
		\includegraphics[width=\linewidth]{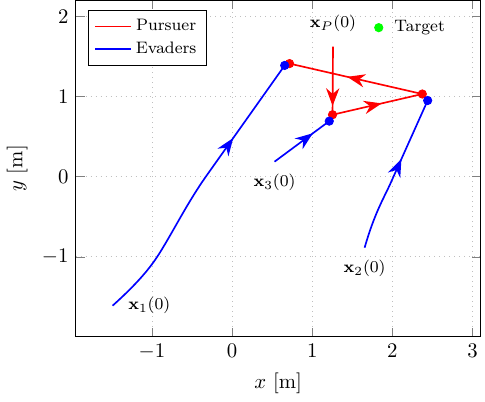}
		\caption{Example \ref{example:sim1}: Trajectories of a \texttt{1v3} aTGG illustrating Theorem~\ref{thm:ftcapture}}
		\label{fig:sim1}
	\end{subfigure}\hfill
	\begin{subfigure}[t]{0.32\textwidth}
		\centering
		\includegraphics[width=\linewidth]{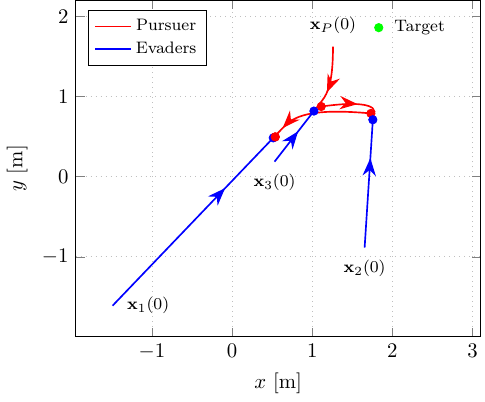}
		\caption{Example \ref{example:sim2}: Trajectories of a \texttt{1v3} aTGG with evader deviations illustrating Theorem~\ref{theorem:finite_safety}}
		\label{fig:sim1_dev}
	\end{subfigure}\hfill
	\begin{subfigure}[t]{0.32\textwidth}
		\centering
		\includegraphics[width=\linewidth]{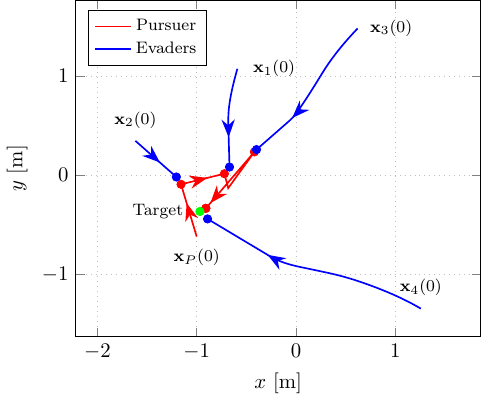}
		\caption{Example \ref{example:sim3}: Trajectories of a \texttt{1v4} aTGG with sequence switching illustrating Theorem~\ref{thm:ftcapture}}
		\label{fig:sim2}
	\end{subfigure}
	
	\vspace{3mm}
	
	\begin{subfigure}[t]{0.32\textwidth}
		\centering
		\includegraphics[width=\linewidth]{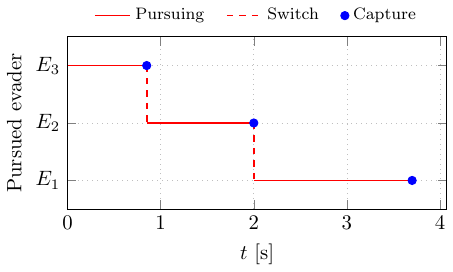}
		\caption{Example \ref{example:sim1}: Timing diagram}
		\label{fig:sim1_seq}
	\end{subfigure}\hfill
	\begin{subfigure}[t]{0.32\textwidth}
		\centering
		\includegraphics[width=\linewidth]{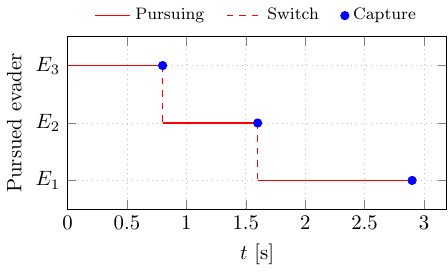}
		\caption{Example \ref{example:sim2}: Timing diagram}
		\label{fig:sim1_dev_seq}
	\end{subfigure}\hfill
	\begin{subfigure}[t]{0.32\textwidth}
		\centering
		\includegraphics[width=\linewidth]{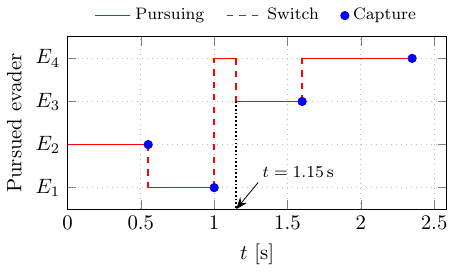}
		\caption{Example \ref{example:sim3}: Timing diagram}
		\label{fig:sim2_seq}
	\end{subfigure}
	
	\caption{Simulation results for \texttt{1vn} aTGGs. Top row: agent trajectories. Bottom row: the corresponding timing diagrams, showing the pursued evader selected at each sample and the capture instants.}
	\label{fig:simulations}
\end{figure*}

In this subsection, we evaluate the proposed pursuer strategies \eqref{eq:SD_controller} and \eqref{eq:SD_controller_robust} for games with more than two evaders ($n>2$) and examine {their} robustness to deviations by the evaders from their assumed optimal strategies. The simulations also illustrate the state-dependent nature of the capture sequence, showing that the pursuer may dynamically switch between evaders as their relative threats evolve. To highlight this behaviour, we include, alongside the agent trajectories, a timing diagram indicating which evader is being pursued at each instant. All positions and distances are in metres, and the agents move at $1\mathrm{m/s}$. 

\begin{example}
	\label{example:sim1}
	Consider a \texttt{1v3} aTGG involving one pursuer and three evaders. The stationary target is located at $(1.83\mathrm m,1.86\mathrm m)$, the pursuer is initialized at $(1.259\mathrm m,1.623\mathrm m)$, and the three evaders are initialized at $(-1.492\mathrm m,-1.610\mathrm m)$, $(1.654\mathrm m,-0.886\mathrm m)$, and $(0.529\mathrm m,0.188\mathrm m)$, respectively. This initial configuration places the target in the pursuer dominance region. The simulation timestep is $\Delta t=0.05\,\mathrm{s}$, and the pursuer capture radius is $\rho=0.12\mathrm m$ satisfying $\rho>2\Delta t$. Thus, when all agents follow their assumed optimal strategies, the pursuer captures all three evaders (see Theorem \ref{thm:ftcapture}), with the resulting trajectories shown in Figure~\ref{fig:sim1} and the timing diagram shown in Figure \ref{fig:sim1_seq}.
	
	The strategy first directs $P$ to capture $E_3$ at $t=0.85\,\mathrm{s}$, at a distance of $1.32\mathrm m$ from the target. During this interval, the pursuer follows the \texttt{1v1} optimal heading $\theta_3^\star$, while $E_3$ follows its corresponding optimal strategy $\psi_3^\star$. Thus, both agents move directly toward the interception point $I_3$, resulting in straight-line trajectories. In contrast, $E_1$ and $E_2$ continue to follow their respective \texttt{1v1} optimal strategies while the pursuer does not implement the strategies $\thetas{1}$ and $\thetas{2}$. Consequently, their interception points evolve with the game state, resulting in non-straight trajectories during this interval for the two evaders.
	
	After capturing $E_3$, the pursuer proceeds to capture $E_2$ at $t=2.0\,\mathrm{s}$, at a distance of $1.095\mathrm m$ from the target. During this pursuit, both $P$ and $E_2$ again travel along straight-line trajectories. Finally, once the pursuer begins pursuing $E_1$, the latter also follows a straight-line trajectory, resulting in its capture at $t=3.7\,\mathrm{s}$, at a distance of $1.265\mathrm m$ from the target.
\end{example}

\begin{example}
	\label{example:sim2}
	Consider the same initialization as in Example~\ref{example:sim1}. In this example, however, all evaders deviate from their assumed optimal strategies of moving toward their respective \texttt{1v1} interception points and instead move directly toward the target. The pursuer is implemented using the robust strategy \eqref{eq:SD_controller_robust}. The simulation timestep is $\Delta t=0.025\,\mathrm{s}$, and the pursuer capture radius is $\rho=0.12\mathrm m$, which satisfies $\rho\ge4\Delta t$ (Theorem~\ref{theorem:finite_safety}). The resulting trajectories are shown in Figure~\ref{fig:sim1_dev} and the timing diagram is shown in Figure \ref{fig:sim1_dev_seq}.
	
	Unlike Example~\ref{example:sim1}, all three evaders follow straight-line trajectories toward the target throughout the game, as they no longer update their headings according to the \texttt{1v1} interception points. The capture sequence in this particular example remains unchanged as evident from comparing Figures \ref{fig:sim1_seq} and \ref{fig:sim1_dev_seq}: $P$ first captures $E_3$ at $t=0.775\,\mathrm{s}$, at a distance of $1.343\mathrm m$ from the target, followed by $E_2$ at $t=1.55\,\mathrm{s}$, at a distance of $1.201\mathrm m$ from the target. Finally, $E_1$ is captured at $t=2.85\,\mathrm{s}$, at a distance of $1.953\mathrm m$ from the target.
	
	An important distinction from Example~\ref{example:sim1} is the pursuer's trajectory. Since the evaders no longer follow their assumed optimal strategies, the pursuer does not have a fixed interception point toward which both agents move during each individual engagement. Instead, while pursuing $E_i$, the strategy continuously adapts the pursuer's heading to the actual motion of the evader. Consequently, the pursuer's trajectory is generally not a straight line, even during the pursuit of a single evader. Despite the deviations of all three evaders from their assumed strategies, the pursuer successfully captures every evader, although capture is not guaranteed by Theorem~\ref{theorem:finite_safety} in this setting. Moreover, all three captures occur farther from the target than in Example~\ref{example:sim1}, indicating that the evaders' deviations in this scenario result in less advantageous capture locations for the evaders and hence a more favorable outcome for the pursuer.
\end{example}

\begin{example}
	\label{example:sim3}
	Consider a \texttt{1v4} aTGG scenario. The target is positioned at $(-0.968\mathrm m,-0.365\mathrm m)$, while the pursuer is initialized at $(-1.0\mathrm m,-0.618\mathrm m)$. The four evaders are initialized at $(-0.59\mathrm m,1.072\mathrm m)$, $(-1.617\mathrm m,0.346\mathrm m)$, $(0.621\mathrm m,1.479\mathrm m)$, and $(1.258\mathrm m,-1.344\mathrm m)$, respectively. The simulation timestep is $\Delta t=0.05\,\mathrm{s}$, and the pursuer capture radius is $\rho=0.12\mathrm m$, satisfying $\rho>2\Delta t$. The game starts with the target in the pursuer dominance region, and all agents follow their assumed optimal strategies. The resulting trajectories are shown in Figure~\ref{fig:sim2} and the timing diagram is shown in Figure \ref{fig:sim2_seq}.
	
	The pursuer first captures $E_2$ at $t=0.55\,\mathrm{s}$, at a distance of $0.421\mathrm m$ from the target, followed by the capture of $E_1$ at $t=1.0\,\mathrm{s}$, at a distance of $0.538\mathrm m$ from the target. Thus far, {as in Example~\ref{example:sim1}, the pursuer pursues each evader until its capture}. The subsequent evolution, however, illustrates the ability of the proposed strategy to dynamically change the capture sequence. Following the capture of $E_1$, the pursuer initially moves toward $E_4$. As the game state evolves, the relative threats posed by the remaining evaders change, causing the pursuer to switch its objective and redirect toward $E_3$ at $t=1.15\,\mathrm s$. This switch is illustrated in the timing diagram \chg{in} Figure \ref{fig:sim2_seq}. The pursuer subsequently captures $E_3$ at $t=1.6\,\mathrm{s}$, at a distance of $0.845\mathrm m$ from the target. 	After capturing $E_3$, the pursuer redirects toward the remaining evader $E_4$ and captures it at $t=2.35\,\mathrm{s}$, at a distance of $0.108\mathrm m$ from the target. This example demonstrates that the capture sequence need not be fixed \emph{a priori}; instead, it can change dynamically as the relative threat posed by the remaining evaders evolves with the game state.
\end{example}

\section{Conclusion}
\label{sec:conclusion}
This paper studied a \texttt{1vn} aTGG involving one informed pursuer and $n$ decentralized evaders under Assumption~\ref{assumption}. In this setting, the pursuer must contend with all evaders simultaneously, with no single heading necessarily optimal against all of them. To address this challenge, we introduced a state-dependent threat function for each evader and formulated the pursuer’s decision problem as a multi-objective optimization problem (MOOP). We analytically derived the corresponding Pareto-optimal solution set, whose elements are non-dominated among all possible headings. However, Pareto optimality alone does not guarantee target safety or finite-time capture of all evaders. To establish these guarantees in a framework amenable to real-world robotic implementation, we proposed a sampled-data strategy that selects, at each sampling instant, the one-versus-one optimal heading against the evader {that will be closest to the target at the next sampling instant}. This selection rule does not prescribe a capture order a priori and dynamically prioritizes the most imminent threat. We showed that the resulting strategy guarantees target safety and finite-time capture of all evaders, provided that the target initially lies within the pursuer’s dominance region  {and the capture radius exceeds twice the per-step travel distance}. Hardware experiments demonstrated the real-time implementability of the proposed strategy, while numerical simulations illustrated its theoretical guarantees and the dynamic switching of the capture sequence.

We further considered a relaxation of Assumption~\ref{assumption} by allowing arbitrary evader heading directions. We augmented the proposed strategy with a reactive component and established a robust target-safety guarantee under this relaxed setting, albeit with {a larger capture radius of at least four times the per-step travel distance}. 


As part of future work, we aim to extend the framework to a \texttt{1vn} aTGG involving a faster pursuer, where the resulting geometry may admit interesting analogues to the current formulation, with Apollonius circles replacing perpendicular bisectors. Finally, we intend to investigate more general multiplayer configurations involving arbitrary numbers of pursuers and evaders, with the broader goal of developing a unified framework for asymmetric pursuit-evasion interactions.

\bibliographystyle{IEEEtran}
\bibliography{multievader_updated}

\end{document}